\documentclass[journal]{IEEEtran}
\IEEEoverridecommandlockouts
\usepackage{cite}
\usepackage{amsmath,amssymb,amsfonts}
\usepackage{algorithmic}
\usepackage{graphicx}
\usepackage{textcomp}
\usepackage{xcolor}
\usepackage{caption}
\usepackage{subcaption}
\usepackage{amsthm}
\newtheorem{theorem}{Theorem}
\usepackage{comment}

\def\BibTeX{{\rm B\kern-.05em{\sc i\kern-.025em b}\kern-.08em
    T\kern-.1667em\lower.7ex\hbox{E}\kern-.125emX}}
\author{Ao Chen, Wei Chen, \IEEEmembership{Senior Member, IEEE}, Bo Ai, \IEEEmembership{Fellow,~IEEE}, Yuxuan Sun, \IEEEmembership{Member, IEEE}, Lin Dai, \IEEEmembership{Senior Member, IEEE}
\thanks{
Ao Chen, Wei Chen, Bo Ai, and Yuxuan Sun are with the School of Electronic and Information Engineering, Beijing Jiaotong University, Beijing 100044, China. Lin Dai is with the Department of Electrical Engineering, City University of Hong Kong, Hong Kong. (e-mail: \{aochen, weich, boai, yxsun\}@bjtu.edu.cn, lindai@cityu.edu.hk).}}

\title{Parameter-Decoupled SBL-GRU: A Deep Unfolding Architecture for Grant-Free Massive Access\\
}
\begin{document}
\maketitle

\begin{abstract}
Grant-free massive access is an important enabler of massive machine-type communications (mMTC) and future 6G massive communication, where a base station (BS) must jointly perform activity detection (AD) and channel estimation (CE) for many sporadically active devices under limited pilot resources. Driven by the stringent reliability and massive connectivity requirements of 6G networks, there is an urgent need for advanced receiver designs that can achieve massive access with high efficiency. To address this challenge, we derive a parameter-decoupled sparse Bayesian learning (PD-SBL) algorithm by introducing auxiliary variables and convex upper-bound approximations, which lead to coordinate-wise hyperparameter updates with monotonic descent under suitable step-size conditions. Building on this unfolding-friendly structure, we propose a model-driven deep unfolding network, termed PD-SBL-GRU, that maps PD-SBL iterations into a gated recurrent unit (GRU) architecture. In the resulting recurrent cell, the reset gate implements element-wise reweighting, the candidate state realizes an SBL-inspired signed shrinkage operation, and the update gate propagates hyperparameter information across layers to enable iterative refinement. PD-SBL-GRU combines Bayesian sparsity modeling with recurrent gating, providing an interpretable and effective receiver for grant-free massive access. Additionally, we provide a network analysis and evaluate the proposed design via simulations. The simulation results show that the PD-SBL-GRU network outperforms the existing advanced methods, providing accurate AD and CE for massive access.
\end{abstract}

\begin{IEEEkeywords}
6G massive communication, grant-free massive access, deep unfolding network, sparse Bayesian learning, deep learning
\end{IEEEkeywords}

\section{Introduction}
As a cornerstone of next-generation information infrastructure, the Internet of Things (IoT) and 6G massive communication are expected to support ubiquitous connectivity for a huge population of low-power devices \cite{gao2023compressive}. In the future 6G massive communication, the device density in massive communication is expected to reach extremely high levels (e.g., on the order of $10^7$ devices/km$^2$), which imposes stringent requirements on receiver accuracy and efficiency \cite{wang2023road}. Moreover, typical 6G massive communication applications, such as industrial IoT and environmental monitoring, generate short, sporadic packets, which place stringent requirements on access latency, signaling overhead, and receiver scalability \cite{you2025next}. Consequently, designing efficient random-access mechanisms has become a key enabler for massive connectivity. Random access establishes the uplink transmission link between devices and the base station (BS) and is commonly categorized as grant-based or grant-free depending on whether explicit scheduling handshakes are required \cite{10908985, 10980184}. Conventional grant-based procedures, such as Long Term Evolution (LTE) rely on multiple rounds of control signaling, which becomes inefficient in 6G massive communication due to the massive number of devices and small payload sizes. Grant-free massive access mitigates this bottleneck by allowing an active device to transmit its pilot and data in a single shot, thereby reducing signaling overhead and access delay \cite{choi2021grant}. However, the resulting uncoordinated transmissions exacerbate the ill-posedness of joint activity detection (AD) and channel estimation (CE), making reliable reception challenging under limited pilot resources.

\begin{figure*}[!t]
\centering
\includegraphics[width=7in]{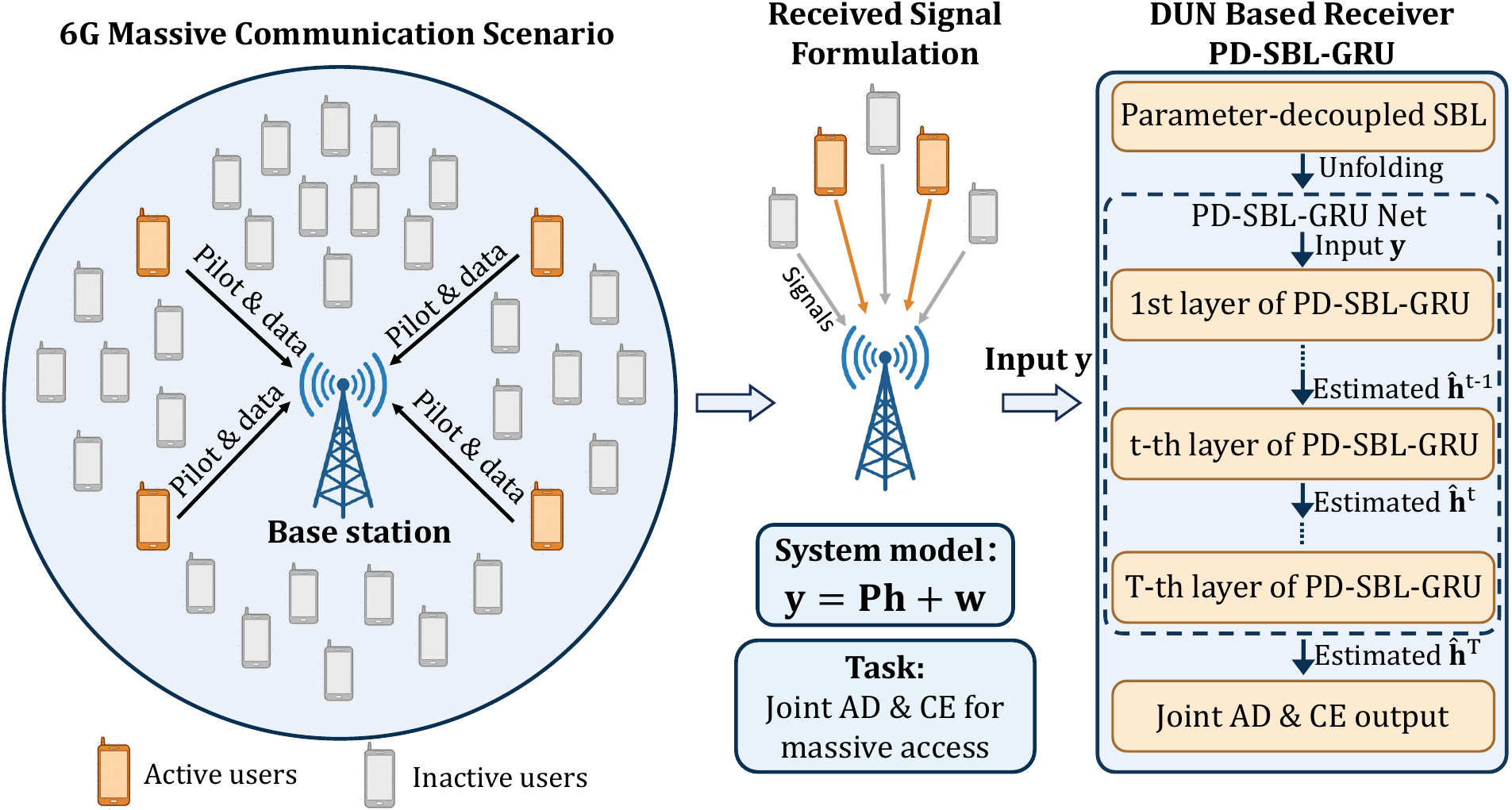}
\caption{Overall framework of DUN-based receiver PD-SBL-GRU for grant-free massive access in 6G massive communication.}
\label{Scenario}
\end{figure*}
\par
To cope with the ill-posed AD and CE task for grant-free massive access in 6G massive communication, one can exploit a key statistical feature of 6G massive communication traffic: in each coherence block, only a small subset of devices is active. This sporadic activity induces a sparse effective channel state information (CSI) vector, which allows joint AD and CE to be cast as a sparse linear inverse problem and tackled using compressed sensing (CS) theory \cite{bai2022data}. Building on this formulation, a variety of CS-based iterative receivers have been investigated, including iterative shrinkage thresholding algorithm (ISTA) \cite{beck2009fast}, orthogonal matching pursuit (OMP) \cite{liang2023cluster}, approximate message passing (AMP) \cite{chen2018sparse,donoho2009message}, and sparse Bayesian learning (SBL) \cite{chen2021joint}. These methods improve access performance by iteratively identifying the support of active users and refining channel estimates, e.g., via denoiser-aided AMP designs that incorporate channel statistics to enhance robustness under noise and fading uncertainty \cite{chen2018sparse}. In particular, greedy pursuits such as OMP are attractive for their simplicity but can be sensitive to noise and pilot coherence, whereas AMP offers favorable complexity and fast convergence under suitable randomness assumptions. By contrast, SBL leverages hierarchical Bayesian priors to deliver more reliable support recovery in coherent and mismatch-prone settings, at the cost of higher per-iteration computation.
\par
While CS-based receivers provide an effective baseline, their performance may degrade in practical grant-free settings with coherent pilots, colored interference, and model mismatch. In particular, many iterative schemes are sensitive to hyperparameter choices and may exhibit slow or unreliable convergence when the sensing matrix is ill-conditioned. Compared with greedy and message-passing methods, SBL is known to be more robust to such effects because it promotes sparsity through Type-II Bayesian inference and is less prone to undesirable local solutions \cite{chen2018sparse}. Accordingly, this work builds on the SBL framework and develops an improved variant that further enhances recovery accuracy by decoupling tightly coupled parameters to obtain more stable and tractable updates.
\par
SBL has also been tailored to massive random access by incorporating additional structures and priors. For example, \cite{chen2021joint} exploited angle-induced cluster sparsity via a novel prior, and \cite{chen2024asynchronous} incorporated time-space information to address asynchronism through a cluster-extended SBL (CE-SBL) design with weighted priors. Despite these advances, CS-based methods still face fundamental constraints: they often rely on manually tuned hyperparameters, generalize poorly across heterogeneous channel conditions, and can become computationally expensive as the system dimension grows with massive IoT deployments. These limitations motivate a paradigm shift toward learning-based approaches.

\par
Motivated by the above limitations, recent studies have increasingly turned to learning-based receivers that retain the structure of iterative inference while improving adaptability. Deep unfolding networks (DUNs) achieve this by mapping each iteration of a model-based algorithm into a network layer and learning a small set of algorithmic parameters from data, thereby combining interpretability with data-driven optimization \cite{AMP_inspired,10615768,10192549,11202965,11025816,11180822}. Compared with black-box deep neural networks, unfolding explicitly embeds the underlying physics and update logic, which typically improves generalization and reduces the need for extensive hyperparameter tuning \cite{9903376}. Existing CS-inspired DUNs can be broadly grouped into three architectural paradigms with distinct advantages:
\begin{itemize}
    \item Basic DUNs. These approaches directly unfold a classical iterative algorithm into a deep unfolding network and learn a set of layer-wise parameters from data, yielding faster convergence and improved recovery performance over the handcrafted iterations. Representative examples include algorithms with learned ISTA (LISTA) \cite{gregor2010learning}, learned AMP (LAMP) \cite{AMP_inspired}, and proximal gradient unfolding \cite{10571841}.
    \item Information-assisted DUNs. Combining DL with available information is another effective solution. Beyond learning algorithm parameters, these methods inject auxiliary knowledge. For example, Bai et al. proposed a deep unfolding algorithm that incorporates prior information, thereby improving access accuracy \cite{9605579}. They also proposed a dictionary learning-based algorithm that jointly performs AD and CE by exploiting historical channel information to construct a cell-specific dictionary \cite{bai2022dictionary}.
    \item Model-driven DUNs. These designs preserve more explicit modeling assumptions while learning only a small number of correction terms, which can and improve generalization in challenging conditions. For example, a model-driven network has been proposed to address the difficulties brought about by asynchronism to achieve asynchronous user access\cite{9390399}. Moreover, the authors in \cite{10304065} proposed a LAMP with a backward propagation (LAMP-BP) algorithm to enhance AD and CE by exploiting the three-layer sparse structure caused by the diversity of data lengths.
\end{itemize}
More related works of DUNs for massive random access can be found in \cite{chen2024signal}.
\par
To address the stringent requirements of massive random access in future 6G massive communication, we focus on uplink grant-free massive access in orthogonal frequency-division multiplexing (OFDM) systems and aim to develop a receiver that can deliver reliable joint AD and CE under massive connectivity and limited pilot resources. Motivated by the developments of DUNs, we pursue a model-driven unfolding design for grant-free massive access by integrating a principled Bayesian inference algorithm with lightweight data-driven parameterization. Specifically, as shown in Fig.~\ref{Scenario}, we first improve the classical SBL receiver by deriving a parameter-decoupled SBL (PD-SBL) algorithm, which decouples the strongly coupled hyperparameter updates and exposes an unfolding-friendly iterative structure. Building on this property, we further unfold PD-SBL into a recurrent topology and propose the parameter-decoupled sparse Bayesian learning-gated recurrent unit (PD-SBL-GRU) network. By embedding SBL variables into GRU-style gates and hidden states, the proposed network propagates hyperparameter information across layers to capture inter-iteration dependencies, while retaining the interpretability and sparsity-promoting mechanism of SBL. The main contributions of this paper are summarized as follows:
\begin{itemize}
    \item We consider uplink grant-free massive access in OFDM systems and formulate joint AD and CE as a sparse linear inverse problem. To meet the high reliability requirements of 6G massive communication, we develop a parameter-decoupled SBL (PD-SBL) algorithm for joint AD and CE, where auxiliary variables and convex upper bounds are introduced to decouple the non-separable hyperparameter couplings in the original SBL objective. The resulting reformulation yields explicit coordinate-wise updates with guaranteed monotonic descent, improves the sparse recovery performance over classical SBL, and provides a theoretically grounded backbone for deep unfolding.
    \item Building on PD-SBL, we propose a model-driven DUN, PD-SBL-GRU, by mapping PD-SBL iterations into GRU cells. This principled unfolding preserves the sparsity-promoting structure and interpretability of SBL while exploiting gated memory to capture inter-iteration dependencies, leading to improved AD and CE accuracy and faster convergence. We provide a canonical PD-SBL-GRU mapping and analyze the approximations required to implement the SBL updates within a GRU cell, thereby justifying the reliability of the proposed architecture.
    \item We provide a complexity analysis of the proposed PD-SBL-GRU network. Additionally, we further present a systematic theoretical error discussion, including modeling, approximation, and estimation errors, to explain the performance gains of the proposed unfolding receiver over classical iterative baselines.
    \item We construct various experiments to demonstrate the superiority of the proposed PD-SBL algorithm and PD-SBL-GRU network in improving the AD and CE for user access. Experimental results show that the proposed network outperforms both the traditional CS methods and existing advanced DUNs.
\end{itemize}
\par
The rest of the paper is organized as follows. Section~II presents the system model and receiver description. Section~III derives the PD-SBL algorithm. Section~IV introduces the proposed PD-SBL-GRU network. Numerical results are provided in Section~V, followed by conclusions in Section~VI.
\par
\textit{Notation:} The notations in this paper are defined as follows. Boldface lowercase letters and uppercase letters represent vectors and matrices, respectively. Normal letters represent scalars. $\mathbb{R}$ represents the real number field. Mathcal letters like $\mathcal{N}$ represent sets. $(\cdot)^\top$ and $(\cdot)^{-1}$ denote the transposition operation and the inverse operation, respectively. $\|\cdot\|_2$ denotes the $\ell_2$ norm. $\odot$ and $\oslash$ denote the element-wise (Hadamard) multiplication and division between two vectors or matrices, respectively. $(\cdot)^{\circ 2}$ represents the element-wise square operation.

\section{System Description}
We consider an uplink OFDM system for grant-free massive access, where only a small subset of devices is active within each coherence block and transmits pilots and data to the BS in one step. We first specify the system model and derive the corresponding received-signal representation at the BS. This formulation makes the sporadic activity-induced sparsity explicit and naturally casts joint AD and CE as a sparse Bayesian inference problem, which motivates the proposed PD-SBL-GRU receiver developed in the subsequent sections.

\subsection{System Model}
We consider a typical uplink 6G massive communication scenario where a single-antenna BS is located at the center of a circular cell with radius $R$, serving $N$ single-antenna devices uniformly distributed in the cell. Let $\mathcal{N}=\{1,\ldots,N\}$ denote the device set. The system operates in a slotted manner, where each slot coincides with one channel coherence block. Due to sporadic traffic, only a subset $\mathcal{N}_k\subseteq\mathcal{N}$ is active in slot $k$. We define an activity indicator $a_n\in\{0,1\}$ for device $n$, where $a_n=1$ indicates that the device is active and $a_n = 0$ otherwise.
\par
We adopt a grant-free massive access protocol. Each active device transmits a pre-assigned pilot together with its data in a single shot. Specifically, device $n$ is assigned a non-orthogonal pilot sequence $\mathbf{p}_n\in\mathbb{R}^{M}$, and we stack all pilots into $\mathbf{P}=[\mathbf{p}_1,\ldots,\mathbf{p}_N]\in\mathbb{R}^{M\times N}$, where $M$ is the pilot length. For packet generation, we use the ``generate-at-will'' model \cite{8000687}: in each slot, an active device generates a fresh status-update packet and transmits it. Unless otherwise stated, we assume that the arrivals of pilots from active devices are synchronized at the BS within each slot. Moreover, the activity pattern follows an i.i.d. Bernoulli model with activation probability specified in Section~IV.
\par
We assume a block-fading channel model: within each coherence time block, the channel remains constant, and it changes independently from slot to slot. Under this assumption, the BS observation $\mathbf{y}\in\mathbb{R}^{M}$ in a given slot can be written as:
\begin{equation}
    \label{eq1}
    \mathbf{y}=\sum_{n\in\mathcal{N}}a_nh_n\mathbf{p}_n+\mathbf{w}=\mathbf{P}\mathbf{h}+\mathbf{w},
\end{equation}
where $h_n$ denotes the effective CSI coefficient of device $n$, $\mathbf{h}=[a_1h_1,\ldots,a_Nh_N]^\top\in\mathbb{R}^{N}$ is the resulting sparse effective CSI vector, and $\mathbf{w}\in\mathbb{R}^{M}$ is additive white Gaussian noise (AWGN) with variance $\epsilon^2$, which is normalized by the transmit power. Since only a small subset of devices is active in each slot, $\mathbf{h}$ is sparse, and recovering it from \eqref{eq1} amounts to a sparse linear inverse problem, which can be effectively addressed using algorithms based on CS theory. 

\subsection{Problem Formulation}
When the BS receives the signal $\mathbf{y}$, it aims to perform AD and CE to obtain the index sets $\mathcal{\hat{K}}$ of the active users and the corresponding estimated CSI vector $\mathbf{\hat{h}}$. Given $\hat{\mathcal{K}}$, data detection can be carried out using a low-dimensional least-squares (LS) refinement on the active subspace. Therefore, the core task is to recover the sparse vector $\mathbf{h}$ from \eqref{eq1}, which can be posed as
\begin{equation}
    \label{eq2}
    \min_{\mathbf{h}}\|\mathbf{h}\|_0\quad\mathrm{s.t.}\quad\|\mathbf{y}-\mathbf{P}\mathbf{h}\|_2^2\leq\epsilon,
\end{equation}
where $\mathbf{P}$ is the pilot matrix, which is known at the BS, $\epsilon>0$ is determined by the noise level, and $\|\mathbf{h}\|_0$ counts the number of nonzero entries. However, this problem ~\eqref{eq2} is NP-hard and difficult to solve. A common convex surrogate is the $\ell_1$-regularized formulation
\begin{equation}
    \label{eq3}
    \min_{\mathbf{h}}\|\mathbf{h}\|_1\quad\mathrm{s.t.}\quad\|\mathbf{y}-\mathbf{P}\mathbf{h}\|_2^2\leq\epsilon,
\end{equation}
where $\|\cdot\|_1$ denotes the $\ell_1$ norm.
\par
In 6G massive communication with a limited number of pilots, purely convex CS-based receivers may suffer from performance loss due to sensing-matrix coherence, model mismatch, and the need for careful regularization tuning. By contrast, sparse Bayesian learning (SBL) promotes sparsity via Type-II maximum likelihood with hierarchical priors, yielding adaptive non-convex penalties that often provide more accurate support and amplitude estimates under coherent dictionaries \cite{wipf2004sparse}. Motivated by this, we develop an AI-enhanced SBL-based receiver in which the SBL iterations are unfolded into a GRU network, retaining model interpretability while enabling data-driven parameter optimization. We will describe and analyze it in Sections III and IV.

\section{Parameter-Decoupled SBL Algorithm}
This section develops the proposed PD-SBL algorithm, which bridges classical SBL inference and the subsequent PD-SBL-GRU unfolding network. Starting from the standard SBL objective, we reformulate the optimization so that the hyperparameters admit decoupled, coordinate-wise updates via auxiliary variables and tractable upper-bound approximations. This reformulation preserves the key reweighting and shrinkage behavior of SBL while exposing an iteration structure that can be explicitly interpreted as operations within a gated recurrent cell. For completeness, we first review the classical SBL model and its cost function, and then derive the PD-SBL iterations and discuss the structural properties that make them particularly amenable to deep unfolding, which will be exploited in Section~IV.

\subsection{Sparse Bayesian Learning}
The network design is built upon the SBL framework, which is widely recognized for its effectiveness and accuracy in sparse recovery problems \cite{wipf2004sparse}. The problem described in~(\ref{eq1}) can be formulated as a single measurement vector (SMV) sparse recovery problem under the CS paradigm. Specifically, SBL assumes the Gaussian likelihood model, which is given by:
\begin{equation}
\begin{aligned}
    p(\mathbf{y}|\mathbf{h})&=(2\pi\epsilon^2)^{-1/2}\exp\left(-\frac{1}{2\epsilon^2}\|\mathbf{y}-\mathbf{P}\mathbf{h}\|_2^2\right)\\
    &=\mathcal{N}(\mathbf{P}\mathbf{h},\epsilon^2\mathbf{I}_N),
\end{aligned}
\end{equation}
where $\|\cdot\|_2$ is the $\ell_2$ norm and $\mathcal{N}$ denotes the Gaussian distribution. Assume that the unknown coefficient vector $\mathbf{h}$ follows a parameterized complex Gaussian prior $p(\mathbf{h};\boldsymbol{\gamma})\triangleq \mathcal{N}(0,\boldsymbol{\gamma})$, where $\boldsymbol{\gamma} = [\gamma_1,\ldots,\gamma_N]^T$ is a parameter vector. Therefore, the posterior of $\mathbf{h}$ can be derived in the Gaussian form as \cite{wipf2004sparse}:
\begin{equation}p(\mathbf{h}|\mathbf{y};\boldsymbol{\gamma})=\mathcal{N}(\boldsymbol{\mu},\boldsymbol{\Sigma_\mathbf{y}}),
\end{equation}
with mean $\boldsymbol{\mu}$ and covariance matrix $\boldsymbol{\Sigma}_{\mathbf{y}}$ given by:
\begin{equation}
  \label{eq4}
  \begin{aligned}
      &\boldsymbol{\mu}=\epsilon^{-2}\boldsymbol{\Sigma_\mathbf{y}}\mathbf{P}\mathbf{y},\\
      &\boldsymbol{\Sigma_\mathbf{y}}=(\epsilon^{-2}\mathbf{P}^\top\mathbf{P}+\boldsymbol{\Gamma})^{-1},
  \end{aligned}
\end{equation}
where $\boldsymbol{\Gamma}\triangleq\mathrm{diag}(\boldsymbol{\gamma})$ and $(\cdot)^\top$ denotes the matrix transpose. The maximum a posterior (MAP) estimate of $\mathbf{h}$ corresponds to the mean of its posterior distribution:
\begin{equation}
    \label{eq5}
    \mathbf{h}_{\mathrm{MAP}}=(\mathbf{P}^\top\mathbf{P}+\epsilon^{-2}\boldsymbol{\Gamma})^{-1}\mathbf{P}\mathbf{y}.
\end{equation}
This shifts the solution strategy from directly estimating $\mathbf{h}$ to optimizing the hyperparameter vector $\boldsymbol{\gamma}$ from a Bayesian perspective. Accordingly, we treat $\mathbf{h}$ as a hidden variable and maximize the likelihood with respect to $\boldsymbol{\gamma}$. This leads to minimizing the negative log-likelihood $-\log p(\mathbf{y;\boldsymbol{\gamma},\epsilon})$ as in \cite{wipf2004sparse}. Then the effective SBL cost function becomes:
\begin{equation}
    \begin{aligned}
    \mathcal{L}(\boldsymbol{\gamma})&=-\log\int p(\mathbf{y}|\mathbf{h})p(\mathbf{h};\boldsymbol{\gamma})d\mathbf{h}\\&\equiv\mathbf{y}^{\top}(\mathbf{P\Gamma P^\top}+\epsilon^2\mathbf{I})^{-1}\mathbf{y}+\log|\mathbf{P\Gamma P^\top}+\epsilon^2\mathbf{I}|.
    \end{aligned}
    \label{eq11}
\end{equation}
Once the optimal $\boldsymbol{\gamma}$ is obtained, the optimal estimate of $\mathbf{h}$ can be computed via (\eqref{eq5}). SBL has been widely used in sparse recovery and inverse problems due to its strong support-recovery capability \cite{wipf2004sparse,5419071,wipf2011latent}. Nevertheless, in grant-free massive access, conventional SBL can be computationally demanding because each iteration involves large matrix inversions and log-determinant evaluations. In addition, the hyperparameters are strongly coupled through non-separable terms in \eqref{eq11}, which complicates the design of simple, stable updates and limits the suitability of vanilla SBL for deep unfolding. These issues motivate the parameter-decoupled reformulation developed next, which yields explicit coordinate-wise reweighting and shrinkage updates and provides a clean backbone for the proposed PD-SBL-GRU unfolding architecture.

\subsection{Parameter-Decoupled SBL Iterations}
The SBL objective \eqref{eq11} can be minimized using iterative reweighted $\ell_1$ and $\ell_2$ schemes \cite{5419071}. However, naively unfolding such approaches typically introduces an inner optimization subproblem at every layer, leading to high per-layer complexity and cumbersome backpropagation through the embedded solvers. More critically, the weights are functions of the full covariance and log-determinant terms, which couple all components of $\boldsymbol{\gamma}$ and hinder simple coordinate-wise updates. These observations motivate us to decouple $\boldsymbol{\gamma}$ by constructing tractable upper bounds and auxiliary-variable reformulations \cite{he2017bayesian}, thereby obtaining explicit PD-SBL iterations that are well suited for efficient deep unfolding.
We first handle the log-determinant term in \eqref{eq11}. Define $f(\boldsymbol{\gamma})\triangleq\log\big|\mathbf{P\Gamma P^\top}+\epsilon^2\mathbf{I}\big|$, where $\boldsymbol{\Gamma}=\mathrm{diag}(\boldsymbol{\gamma})$ and $\boldsymbol{\gamma}\geq\mathbf{0}$. Since $\log|\cdot|$ is concave over the positive definite cone and $\mathbf{P\Gamma P^\top}+\epsilon^2\mathbf{I}$ is affine in $\boldsymbol{\gamma}$, $f(\boldsymbol{\gamma})$ is concave in $\boldsymbol{\gamma}$. Hence, its first-order Taylor expansion at any reference point $\tilde{\boldsymbol{\gamma}}$ provides a global upper bound \cite{boyd2004convex}:
\begin{equation}
    f(\boldsymbol{\gamma})\leq f(\tilde{\boldsymbol{\gamma}})+(\boldsymbol{\gamma}-\boldsymbol{\tilde{\gamma}})^\top\nabla f(\boldsymbol{\tilde{\gamma}}).
    \label{eq14}
\end{equation}
This linearizes the log-determinant term. Next, we upper-bound the quadratic term $\mathbf{y}^{\top}(\mathbf{P\Gamma P^\top}+\epsilon^2\mathbf{I})^{-1}\mathbf{y}$, whose direct minimization is expensive due to the matrix inverse, by introducing an auxiliary variable $\mathbf{s}_1$:
\begin{equation}
    g(\boldsymbol{\gamma})=\mathbf{y}^{\top}(\mathbf{P\Gamma P^\top}+\epsilon^2\mathbf{I})^{-1}\mathbf{y}\leq \epsilon^{-2}\|\mathbf{y}-\mathbf{P}\mathbf{s}_1\|_2^2+\mathbf{s}_1^\top\boldsymbol{\Gamma}^{-1}\mathbf{s}_1,
    \label{eq12}
\end{equation}
where $\mathbf{s}_1$ is an auxiliary variable used to upper-bound the quadratic form and separate the dependence on $\boldsymbol{\gamma}$. The term $\epsilon^{-2}\|\mathbf{y}-\mathbf{P}\mathbf{s}_1\|_2^2$ is a (scaled) least-squares data-fidelity term, whereas $\mathbf{s}_1^{\top}\boldsymbol{\Gamma}^{-1}\mathbf{s}_1$ acts as a quadratic regularizer weighted by $\boldsymbol{\gamma}$. Inequality \eqref{eq12} holds for all $\mathbf{s}_1$, and the tight holds at \cite{wipf2011latent}:
\begin{equation}
    \mathbf{s}_1=\boldsymbol{\Gamma}\mathbf{P}^{\top}(\mathbf{P\Gamma P^\top}+\epsilon^2\mathbf{I})^{-1}\mathbf{y}
    \label{s1}
\end{equation}
Let $h(\mathbf{s}_1)\triangleq\epsilon^{-2}\|\mathbf{y}-\mathbf{P}\mathbf{s}_1\|_2^2$. Its gradient is Lipschitz continuous with constant $L=\frac{2}{\epsilon^2}\|\mathbf{P}^\top\mathbf{P}\|_2$ because $\nabla^2 h(\mathbf{s}_1)=\frac{2}{\epsilon^2}\mathbf{P}^\top\mathbf{P}$. Hence, by the descent lemma, for any reference point $\tilde{\mathbf{s}}_1$ \cite{boyd2004convex},
\begin{equation}
    \begin{aligned}
    h(\mathbf{s}_1)
    &\leq h(\tilde{\mathbf{s}}_1)+(\mathbf{s}_1-\tilde{\mathbf{s}}_1)^\top\nabla h(\tilde{\mathbf{s}}_1)+\frac{L}{2}\|\mathbf{s}_1-\tilde{\mathbf{s}}_1\|_2^2\\
    &\leq h(\tilde{\mathbf{s}}_1)+(\mathbf{s}_1-\tilde{\mathbf{s}}_1)^\top\nabla h(\tilde{\mathbf{s}}_1)+\frac{1}{\mu}\|\mathbf{s}_1-\tilde{\mathbf{s}}_1\|_2^2,
    \label{eq13}
    \end{aligned}
\end{equation}
where $\mu\in\big(0,\epsilon^2/\|\mathbf{P}^\top\mathbf{P}\|_2\big)$ is chosen so that $1/\mu\geq L/2$. By combining the bounds in \eqref{eq14}, \eqref{eq12}, and \eqref{eq13}, we obtain a surrogate objective function
\begin{equation}
\begin{aligned}
    &\mathcal{U}(\boldsymbol{\gamma},\tilde{\boldsymbol{\gamma}},\mathbf{s}_1,\tilde{\mathbf{s}}_1) \\
    &\quad = f(\tilde{\boldsymbol{\gamma}})+(\boldsymbol{\gamma}-\boldsymbol{\tilde{\gamma}})^\top\nabla f(\boldsymbol{\tilde{\gamma}})+\mathbf{s}_1^{\top}\boldsymbol{\Gamma}^{-1}\mathbf{s}_1\\
    &\quad\quad +h(\tilde{\mathbf{s}}_1)+(\mathbf{s}_1-\tilde{\mathbf{s}}_1)^\top\nabla h(\tilde{\mathbf{s}}_1)+\frac{1}{\mu}\|\mathbf{s}_1-\tilde{\mathbf{s}}_1\|_2^2,
\end{aligned}
    \label{eq15}
\end{equation}
where $\tilde{\boldsymbol{\gamma}}$ and $\tilde{\mathbf{s}}_1$ are the reference points at which the upper bounds are constructed, and $\mathbf{s}_1$ is the auxiliary variable introduced in \eqref{eq12}. The original SBL cost is then minimized by iteratively minimizing the surrogate \eqref{eq15} in a majorization-minimization fashion.
\par
Starting from an arbitrary iterate $\boldsymbol{\gamma}^{(t)}$, we set
\begin{subequations}\label{eq16}
\begin{align}
    &\tilde{\boldsymbol{\gamma}}^{(t)}=\boldsymbol{\gamma}^{(t)},\label{eq16a}\\
    &\mathbf{s}_1^{(t)}=\boldsymbol{\Gamma}^{(t)}\mathbf{P}^\top\big(\mathbf{P\Gamma^{(t)} P^\top}+\epsilon^2\mathbf{I}\big)^{-1}\mathbf{y},\label{eq16b}\\
    &\tilde{\mathbf{s}}_1^{(t)}=\mathbf{s}_1^{(t)}.\label{eq16c}
\end{align}
\end{subequations}
With these choices, the bounds are tight at $\boldsymbol{\gamma}^{(t)}$, i.e., $\mathcal{L}(\boldsymbol{\gamma}^{(t)})=\mathcal{U}(\boldsymbol{\gamma}^{(t)},\tilde{\boldsymbol{\gamma}}^{(t)},\mathbf{s}_1^{(t)},\tilde{\mathbf{s}}_1^{(t)})$. Therefore, we minimize \eqref{eq15} with respect to $\boldsymbol{\gamma}$ and $\mathbf{s}_1$ while updating the reference points as in \eqref{eq16}, which leads to the following optimization problem at iteration $t$:
\begin{equation}
    \min_{\boldsymbol{\gamma},\mathbf{s}_1}\mathcal{U}(\boldsymbol{\gamma},\tilde{\boldsymbol{\gamma}}^{(t)},\mathbf{s}_1,\tilde{\mathbf{s}}_1^{(t)}).
\end{equation}
With the surrogate \eqref{eq15}, the non-separable optimization over $\boldsymbol{\gamma}$ in \eqref{eq11} is transformed into a sequence of simpler subproblems over $\boldsymbol{\gamma}$ and the auxiliary variable $\mathbf{s}_1$. Note that $\mathbf{s}_1$ and $\boldsymbol{\gamma}$ remain coupled through the tightness condition \eqref{eq16b}; hence, to generate an iterate $\boldsymbol{\gamma}^{(t+1)}$ that guarantees descent of the original SBL objective, we update $\boldsymbol{\gamma}$ and $\mathbf{s}_1$ alternately.
\par
\textit{1) Optimization of $\boldsymbol{\gamma}$:} In this step, we minimize the surrogate function with respect to $\boldsymbol{\gamma}$ while fixing $\mathbf{s}_1$. For notational convenience, we define
\begin{equation}
    (\mathbf{s}_2^{(t)})^{\circ 2}=\nabla f(\tilde{\boldsymbol{\gamma}}^{(t)})=\mathrm{diag}\left[\mathbf{P}^\top(\epsilon^2\mathbf{I}+\mathbf{P}\tilde{\boldsymbol{\Gamma}}^{(t)}\mathbf{P}^\top)^{-1}\mathbf{P}\right],
    \label{s2}
\end{equation}
where $(\cdot)^{\circ 2}$ represents the element-wise square operation. We attach the iteration index $t$ to the variables being updated. By collecting the terms in \eqref{eq15} that depend on $\boldsymbol{\gamma}$ and using \eqref{s2}, we obtain
\begin{equation}
\begin{aligned}
    &\boldsymbol{\gamma}^\top\nabla f(\tilde{\boldsymbol{\gamma}}^{(t)})+\mathbf{s}_1^{(t)}\boldsymbol{\Gamma}^{-1}\mathbf{s}_1^{(t)}\\
    = &(\mathbf{s}_{2}^{(t)})^{\circ 2}\boldsymbol{\gamma}+(\mathbf{s}_{1}^{(t)})^{\circ 2}\oslash{\boldsymbol{\gamma}}
    \label{eq18}
\end{aligned}
\end{equation}
where $\oslash$ denotes the element-wise (Hadamard) division between two vectors. Taking the derivative with respect to $\boldsymbol{\gamma}$ and setting it to zero yields the minimizer $\boldsymbol{\gamma}^*$, which is then used to form the next iteration as
\begin{equation}
    \boldsymbol{\gamma}^*=\mathbf{s}_1^{(t)}\oslash\mathbf{s}_2^{(t)}.
    \label{eq19}
\end{equation} 
\par
\textit{2) Optimization of $\mathbf{s}_1$:} In this step, we minimize the surrogate function with respect to $\mathbf{s}_1$ while fixing $\boldsymbol{\gamma}$. First, substituting \eqref{eq19} into \eqref{eq18} yields
\begin{equation}
    \boldsymbol{{\gamma}}^{(t)\top}\nabla f(\boldsymbol{\tilde{\gamma}}^{(t)})+\mathbf{s}_1(\boldsymbol{\Gamma}^{(t)})^{-1}\mathbf{s}_1=2\mathbf{s}_1\oslash\mathbf{s}_2^{(t)}.
    \label{eq20}
\end{equation}
Next, substituting \eqref{eq20} into \eqref{eq15} and retaining only the terms involving $\mathbf{s}_1$, we obtain the following minimization subproblem with respect to $\mathbf{s}_1$:
\begin{equation}
\begin{aligned}
    & 2\mathbf{s}_1\oslash\mathbf{s}_2^{(t)}+\mathbf{s}_1^\top\nabla h(\tilde{\mathbf{s}}_1^{(t)})+\frac{1}{\mu}\|\mathbf{s}_1-\tilde{\mathbf{s}}_1^{(t)}\|_2^2\\&=2\mathbf{s}_1\oslash\mathbf{s}_2^{(t)}+\frac{1}{\mu}\left\|
    \mathbf{s}_1-\left(\tilde{\mathbf{s}}_1^{(t)}-\mu\nabla h(\tilde{\mathbf{s}}_1^{(t)})\right)\right\|,
    \label{eq21}
\end{aligned}
\end{equation}
By taking the derivative with respect to $\mathbf{s}_1$ and setting it to zero, we obtain
\begin{equation}
    \begin{aligned}
    \mathbf{s}_1^{\star}={}
    &\operatorname{sign}\!\Bigl(\tilde{\mathbf{s}}_1^{(t)}+\mu \mathbf{P}^{\top}\bigl(\mathbf{y}-\mathbf{P}\tilde{\mathbf{s}}_1^{(t)}\bigr)\Bigr)\odot\\
    &\max\!\Bigl(\tilde{\mathbf{s}}_1^{(t)}+\mu \mathbf{P}^{\top}\bigl(\mathbf{y}-\mathbf{P}\tilde{\mathbf{s}}_1^{(t)}\bigr)-2\epsilon^{2}\mathbf{s}_2^{(t)},\,0\Bigr).
    \end{aligned}
    \label{eq22}
\end{equation}
where $\textrm{sign}(\cdot)$ denotes the sign function. To simplify the notation, we define
\begin{equation}
    \mathbf{s}_3^{(t)}=\left(\tilde{\mathbf{s}}_1^{(t)}+\mu \mathbf{P}^{\top}(\mathbf{y}-\mathbf{P}\tilde{\mathbf{s}}_1^{(t)})\right)
    \label{s3},
\end{equation}
then \eqref{eq22} becomes
\begin{equation}
    \mathbf{s}_1^{\star}=\operatorname{sign}(\mathbf{s}_3^{(t)})\odot\max\left(\mathbf{s}_3^{(t)}-2\epsilon^{2}\mathbf{s}_2^{(t)},\,0\right).
    \label{eq25}
\end{equation}
\par
Finally, combining \eqref{eq19} and \eqref{eq25} yields the PD-SBL iteration:
\begin{equation}
    \label{eq28}
    \boldsymbol{\gamma}^{(t+1)}=\textrm{sign}(\mathbf{s}_3^{(t)})\oslash\mathbf{s}_2^{(t)}\left[\mathbf{s}_3^{(t)}-2\epsilon^2\mathbf{s}_2^{(t)}\right]^+.
\end{equation}
The PD-SBL iteration in \eqref{eq28} is intentionally derived to facilitate unfolding into a GRU-type network. In classical SBL, the objective couples all hyperparameters via the log-determinant term and the quadratic form; consequently, updating one coordinate typically depends on the entire parameter vector. This global coupling is incompatible with the local, element-wise computations performed inside a gated recurrent unit (GRU). To obtain an unfolding-friendly form, we reformulate the SBL optimization by introducing the auxiliary variable $\mathbf{s}_1$ and employing convex upper bounds, which leads to a coordinate-wise update with explicit reweighting and shrinkage.
The update in \eqref{eq28} highlights two core SBL mechanisms: (i) introducing auxiliary variables to achieve parameter decoupling and (ii) signed shrinkage. These two operations align naturally with the reset and candidate-state computations in the proposed PD-SBL-GRU cell, which will be analyzed in Section IV. Hence, the parameter-decoupling step is not merely a mathematical rearrangement; it is a crucial step that reveals a computational structure suitable for deep unfolding.
\begin{theorem}[Monotonic Descent of PD-SBL]
    Let $L(\boldsymbol{\gamma})$ denote the SBL objective in~\eqref{eq11}, and let $\{\boldsymbol{\gamma}^{(t)}\}$ be the sequence generated by the PD-SBL updates in~\eqref{eq16}--\eqref{eq28}. Suppose the step size satisfies
    \begin{equation}
        0 < \mu \le \frac{\epsilon^2}{\|\mathbf{P}^{\top}\mathbf{P}\|_2}.
    \end{equation}
    Then, for every iteration $t \ge 0$, the PD-SBL iterates satisfy
    \begin{equation}
        \begin{aligned}
        \mathcal{L}(\boldsymbol{\gamma}^{(t+1)})&\le\mathcal{U}\bigl(\boldsymbol{\gamma}^{(t+1)},\mathbf{s}_1^{(t+1)}\mid\boldsymbol{\gamma}^{(t)},\mathbf{s}_1^{(t)}\bigr)\nonumber\\
        &\le\mathcal{U}\bigl(\boldsymbol{\gamma}^{(t)},\mathbf{s}_1^{(t)}\mid\boldsymbol{\gamma}^{(t)},\mathbf{s}_1^{(t)}\bigr)=\mathcal{L}(\boldsymbol{\gamma}^{(t)}).
        \label{eq:theorem1_chain}
        \end{aligned}
    \end{equation}
    where $\mathcal{U}(\boldsymbol{\gamma},\mathbf{s}_1\mid\boldsymbol{\gamma}^{(t)},\mathbf{s}_1^{(t)})$ denotes the surrogate function defined in~\eqref{eq15} with reference point $(\boldsymbol{\gamma}^{(t)},\mathbf{s}_1^{(t)})$. Consequently, the objective function $L(\boldsymbol{\gamma}^{(t)})$ is non-increasing. Moreover, since $L(\boldsymbol{\gamma})$ is lower bounded, $L(\boldsymbol{\gamma}^{(t)})$ converges to a finite limit.
    \label{theorem1}
\end{theorem}
\par
The proof of Theorem~\ref{theorem1} is provided in the Appendix. Theorem~\ref{theorem1} establishes a monotonic-decrease property of the PD-SBL objective in \eqref{eq11} under the step-size condition $\mu\in (0,\epsilon^2/\|\mathbf{P}^\top\mathbf{P}\|]$, thereby guaranteeing that the cost is non-increasing and eventually stabilizes. This result highlights the theoretical role of PD-SBL: the proposed decoupling is not merely a heuristic reformulation, but a surrogate-based optimization procedure with a rigorous descent guarantee. It provides theoretical support for the proposed coordinate-wise PD-SBL updates and justifies using \eqref{eq28} as a reliable backbone for deep unfolding.
\par
The benefit of PD-SBL is twofold. Compared with conventional SBL, the proposed parameter decoupling removes the strongly coupled hyperparameter dependence in the original objective, leading to explicit coordinate-wise reweighting/shrinkage updates and improved optimization behavior. At the same time, this decoupled update form is much more amenable to deep unfolding, because each iteration can be mapped to a lightweight recurrent cell without introducing an additional inner solver. As will be shown in the numerical results, PD-SBL not only provides a cleaner unfolding backbone but also improves the AD and CE performance over classical SBL under the tested settings. Building on this backbone and inspired by \cite{he2017bayesian}, we further develop the PD-SBL-GRU network in Section IV. This network extends the PD-SBL algorithm through deep unfolding, which not only reduces computational complexity but also achieves additional performance improvements.
\begin{figure*}[htbp]
    \centering \subcaptionbox{Traditional GRU network\label{net_1}}
    {\includegraphics[width=3.47in]{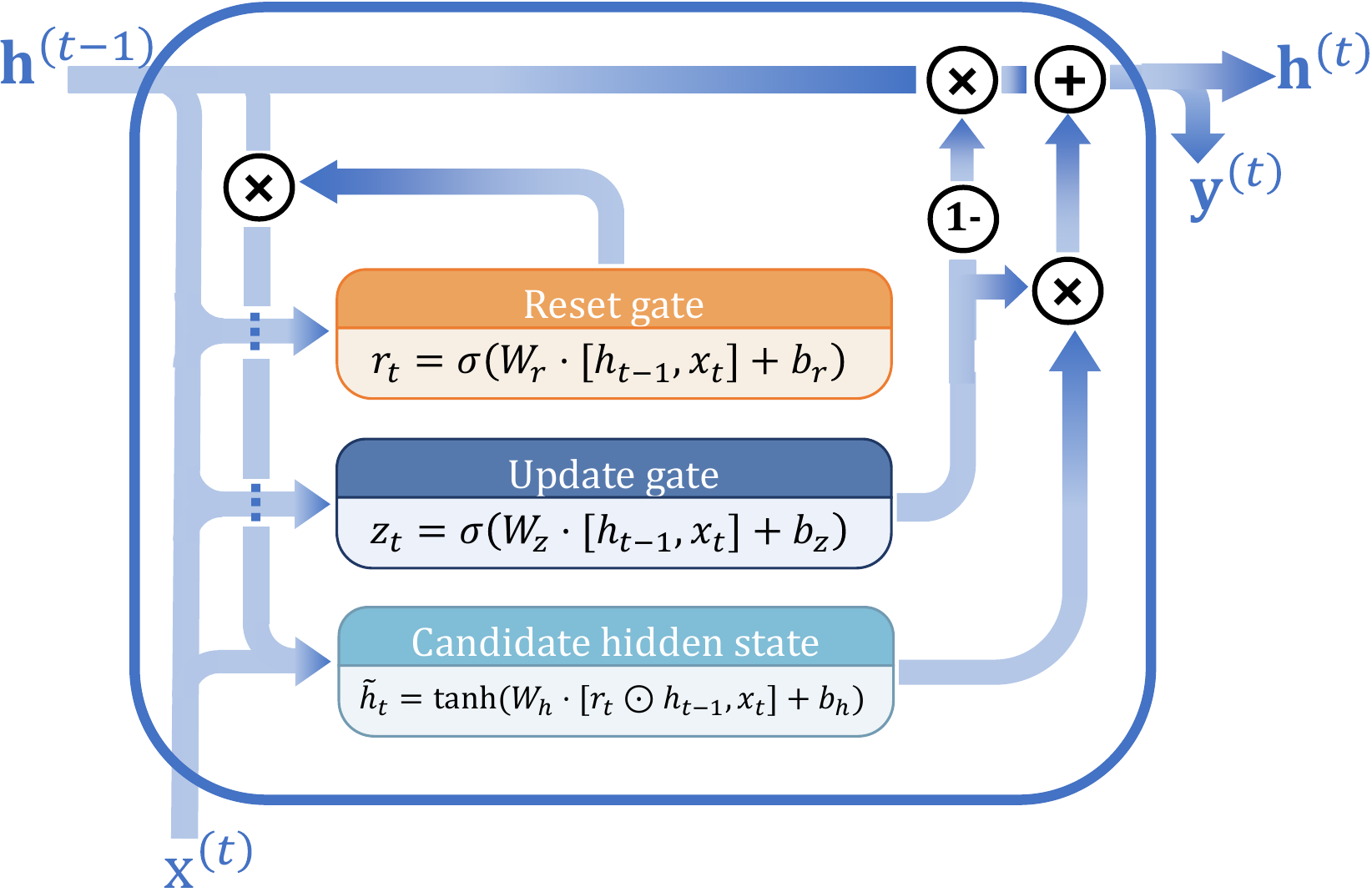}}
    \hfill 
    \subcaptionbox{Proposed PD-SBL-GRU network\label{net_2}}{
    \includegraphics[width=3.47in]{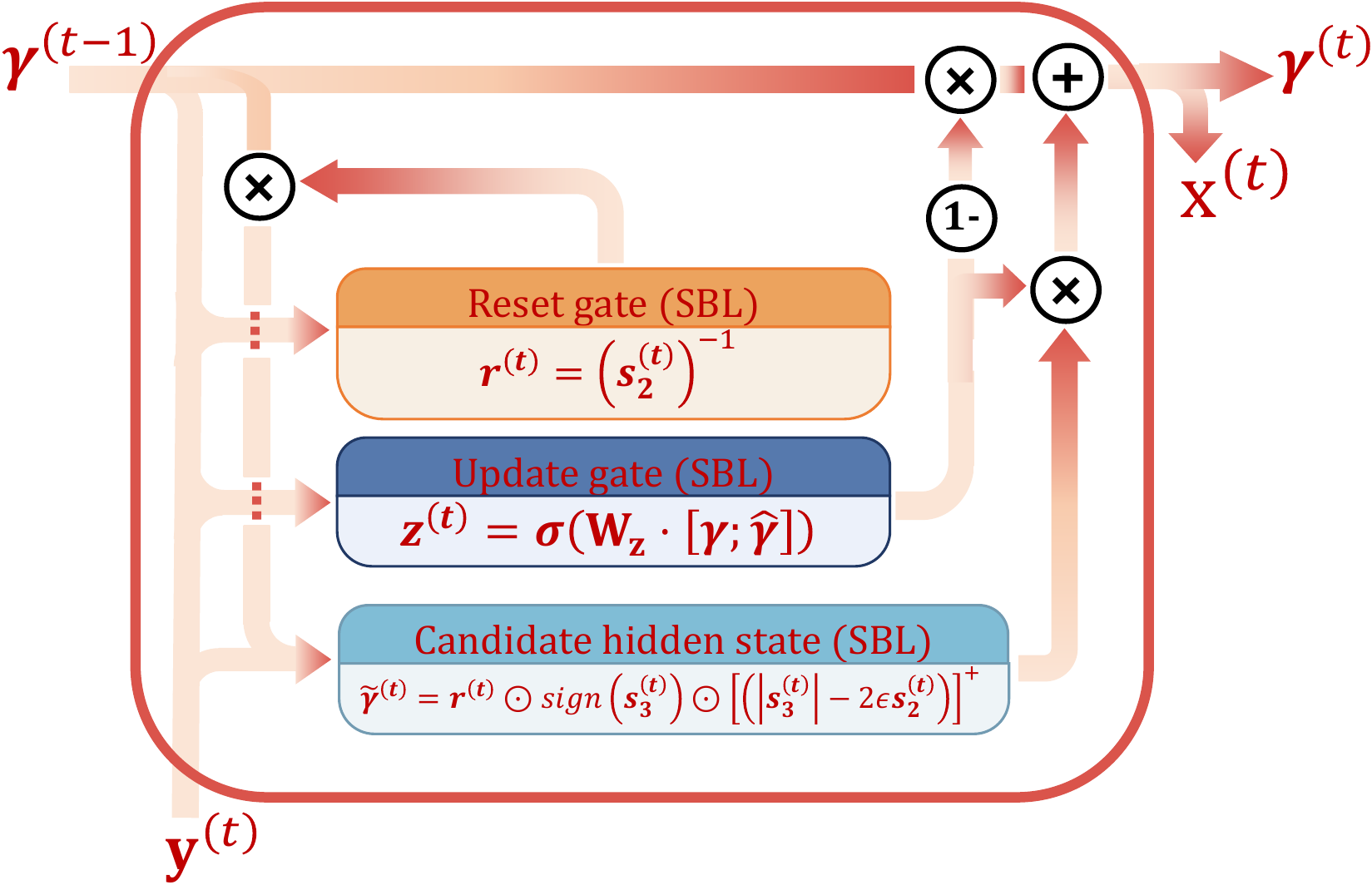}}
	\caption{This figure shows a comparison of the structural diagrams of each layer between (\protect\subref{net_1}) traditional GRU network and (\protect\subref{net_2}) proposed PD-SBL-GRU network. The red typeface represents the difference between the two networks. The subnetworks $[s^{(t)}_1, s^{(t)}_2, s^{(t)}_3]$ are hidden in $[\mathbf{r}^{(t)},\boldsymbol{\tilde{\gamma}}^{(t)}]$, are thus omitted from the diagram for brevity. As illustrated, both networks share the same macroscopic architecture, differing exclusively in the internal mechanisms of their recurrent cells.}
	\label{net}
\end{figure*}
\section{PD-SBL-GRU Network for Grant-Free Massive Access}
In this section, we develop the PD-SBL-GRU network to solve problem~(\ref{eq3}) for joint AD and CE. The main challenge is that the iterative update process involves operations such as reweighting, shrinkage, and refinement, which are not directly expressible using the standard gating and state-update rules of neural networks. To address this issue, we design a principled mapping that links the key components of the PD-SBL update to GRU gates and hidden states, thereby embedding the model-driven recovery mechanism into the recurrent structure. This mapping is non-trivial: it must preserve the theoretical properties of the underlying SBL optimization while leveraging the representation power and data-adaptivity of deep learning. In what follows, we detail the proposed unfolding strategy and discuss the advantages of the resulting AI-enhanced DUNs from an error-source perspective.

\subsection{Unfold PD-SBL into PD-SBL-GRU Network for Random Access}
We unfold the proposed PD-SBL iterations into a GRU-style recurrent network and then apply the resulting PD-SBL-GRU architecture to the massive access scenario to improve access efficiency. Different from most existing DUNs that unfold iterative algorithms into feedforward DNNs, we cast the unfolding as an RNN so that the layer index naturally plays the role of ``time''. This choice is motivated by the ability of RNNs/GRUs to retain historical information through recurrent states, which can be exploited to progressively refine the AD and CE results across layers. Concretely, the output at layer $t-1$ is fed into layer $t$ to refine the current estimate, thereby improving the recovery accuracy of the CSI vector $\mathbf{h}$.
\par
To streamline the unfolding and make the correspondence with the GRU cell explicit, we recall the intermediate quantities $\{\mathbf{s}_1^{(t)}, \mathbf{s}_2^{(t)}, \mathbf{s}_3^{(t)}\}$ defined in~\eqref{s1}, ~\eqref{s2}, and \eqref{s3}, and treat them as subnetworks of the $t$-layer of PD-SBL-GRU:
\begin{equation}
    \begin{aligned}
        \label{eqsubnetwork}
        &
        \boldsymbol{s}_1^{(t)}\triangleq\boldsymbol{\Gamma}^{(t)}\mathbf{P}^\top(\epsilon^2\mathbf{I}+\mathbf{P}\boldsymbol{\Gamma}^{(t)}\mathbf{P}^\top)^{-1}\mathbf{y},\\
        &\boldsymbol{s}_2^{(t)}\triangleq\mathrm{diag}\left[\mathbf{P}^\top(\epsilon^2\mathbf{I}+\mathbf{P}\boldsymbol{\Gamma}^{(t)}\mathbf{P}^\top)^{-1}\mathbf{P}\right]^{\frac{1}{2}},\\
        &\boldsymbol{s}_3^{(t)}\triangleq\boldsymbol{s}_1^{(t)}+\mu\mathbf{P}^{\top}\left(\mathbf{y}-\mathbf{P}\mathbf{h}^{(t)}\right),
        \end{aligned}
\end{equation}
Note that $\mathbf{s}_1^{(t)}$ serves as a proxy for $\mathbf{h}$ because its form matches that of the posterior mean $\mathbf{h}_{\mathrm{MAP}}$.
\par
The subnetworks $\mathbf{s}_1^{(t)}$, $\mathbf{s}_2^{(t)}$, and $\mathbf{s}_3^{(t)}$ are introduced to explicitly expose the key ingredients of the PD-SBL update in \eqref{eq28}. In particular, $\mathbf{s}_1^{(t)}$ approximates the posterior mean $\mathbf{h}_{\mathrm{MAP}}$, so its fixed point provides the estimated channel. The vector $\mathbf{s}_2^{(t)}$ aggregates the coordinate-wise scaling implied by the log-determinant and quadratic terms, thereby controlling the element-wise reweighting. Moreover, $\mathbf{s}_3^{(t)}$ incorporates a residual correction proportional to the mismatch $\mathbf{y}-\mathbf{P}\mathbf{h}^{(t)}$ to further refine the estimate within the recurrent cell. With these definitions, the GRU reset gate and candidate-state update can implement the multiplicative reweighting and thresholding in \eqref{eq28} in a differentiable and trainable manner. Building on the above subnetworks, we unfold PD-SBL into a GRU-based gated mechanism that controls information flow and memory. As shown in Fig.~\ref{net}, it illustrates the correspondence between the standard GRU and the proposed PD-SBL-GRU network. The proposed PD-SBL-GRU retains the same overall GRU topology, while the key differences are confined to the internal cell so that its computations match the PD-SBL update structure. Specifically, the modifications of $t$-th layer in the PD-SBL-GRU network are as follows:
\begin{itemize}
    \item Update gate: 
    \begin{equation}
        \label{eq6}
        \mathbf{z}^{(t)}=\boldsymbol{\sigma}(\mathbf{W}_z\cdot[\boldsymbol{\gamma};\tilde{\boldsymbol{\gamma}}]).
    \end{equation}
    The update-gate form is kept identical to a standard GRU, but its inputs are tailored to the unfolded variables. In particular, \eqref{eq6} uses $\boldsymbol{\gamma}^{(t-1)}$ and $\tilde{\boldsymbol{\gamma}}^{(t)}$ to adaptively control how much historical information from layer $t-1$ is retained when forming the current state at layer $t$.
    \item Reset gate:
    \begin{equation}
        \label{eq7}
        \mathbf{r}^{(t)}=\mathbf{1}\oslash\mathbf{s}_2^{(t)}.
    \end{equation}
    The reset gate is redesigned as \eqref{eq7} to realize the element-wise reweighting in the first part of \eqref{eq28}, thereby injecting PD-SBL's coordinate-wise scaling into the recurrent cell.
    \item Candidate hidden state: 
    \begin{equation}
        \label{eq8}
        \tilde{\boldsymbol{\gamma}}^{(t)}=\mathbf{r}^{(t)}\odot \textrm{sign}(\mathbf{s}_3^{(t)})\odot[(\left|\mathbf{s}_3^{(t)}\right|-2\epsilon\mathbf{s}_2^{(t)})]^+.
    \end{equation}
    The candidate state $\tilde{\boldsymbol{\gamma}}^{(t)}$ in \eqref{eq8} implements the shrinkage/thresholding operation of \eqref{eq28} via element-wise sign and positive-part operators, preserving the sparsity-promoting behavior of PD-SBL.

    \item Current hidden state:
    \begin{equation}
        \label{eq9}
        \boldsymbol{\gamma}^{(t)}=\left( \mathbf{1} - \mathbf{z}^{(t)} \right)\odot \tilde{\boldsymbol{\gamma}}^{(t)}+\mathbf{z}^{(t)} \odot \boldsymbol{\gamma}^{(t-1)}.
    \end{equation}
    The state update blends $\boldsymbol{\gamma}^{(t-1)}$ and $\tilde{\boldsymbol{\gamma}}^{(t)}$ through the learned gate $\mathbf{z}^{(t)}$. When $\mathbf{z}^{(t)}=\mathbf{0}$ and the learnable parameters take their model-based initial values, the network exactly recovers the PD-SBL iteration in \eqref{eq28}, verifying the faithfulness of the unfolding.
\end{itemize}
In \eqref{eq6}--\eqref{eq9}, $\boldsymbol{\sigma}(\cdot)$ denotes the sigmoid function, $\textrm{sign}(\cdot)$ denotes the sign function, $\odot$ denotes the Hadamard product, and $[\cdot]^+$ sets negative entries to zero. We denote by $(\cdot)_{\mathrm{SBL}}$ the SBL-induced recurrent cell, which is mainly characterized by the reset and candidate-state computations in \eqref{eq7} and \eqref{eq8}, where the intermediate quantities $\{\mathbf{s}_1^{(t)},\mathbf{s}_2^{(t)},\mathbf{s}_3^{(t)}\}$ are embedded in $\{\mathbf{r}^{(t)},\tilde{\boldsymbol{\gamma}}^{(t)}\}$.
\par
We now describe how $\boldsymbol{\gamma}$ evolves through the PD-SBL-GRU cell. At layer $t$, the state update is governed by four components (highlighted in Fig.~\ref{net}): the update gate $\mathbf{z}^{(t)}$, the reset gate $\mathbf{r}^{(t)}$, the candidate hidden state $\tilde{\boldsymbol{\gamma}}^{(t)}$, and the current hidden state $\boldsymbol{\gamma}^{(t)}$. The update gate $\mathbf{z}^{(t)}$ balances the contribution of the previous state $\boldsymbol{\gamma}^{(t-1)}$ and the newly computed candidate $\tilde{\boldsymbol{\gamma}}^{(t)}$. The reset gate $\mathbf{r}^{(t)}$ modulates the incoming information used to construct the candidate state. Using these gates, the candidate hidden state $\tilde{\boldsymbol{\gamma}}^{(t)}$ is computed and then combined with $\boldsymbol{\gamma}^{(t-1)}$ to produce the updated state $\boldsymbol{\gamma}^{(t)}$.
\par
This design enables SBL to benefit from the temporal modeling capability of GRU while preserving the sparsity-aware recovery mechanism inherited from PD-SBL. Along the iteration (layer) dimension, the gated state propagation selectively carries forward useful historical information, which stabilizes the updates and improves overall sparse recovery performance. In particular, by feeding $\boldsymbol{\gamma}^{(t-1)}$ into the update gate, the network learns how much of the previous estimate should be retained when forming the current state $\boldsymbol{\gamma}^{(t)}$, thereby enhancing the recovery accuracy of $\mathbf{s}_1$.
\par
In the proposed PD-SBL-GRU network, $\mathbf{P}$, $\mathbf{W}_z$, and $\epsilon$ are treated as learnable parameters and are initialized as the pilot matrix, the identity matrix $\mathbf{I} \in \mathbb{R}^{N \times 2N}$, and the noise level, respectively. Learning these parameters allows the unfolded network to adapt to the data distribution and noise conditions, thereby improving the final recovery performance. After convergence, joint AD and CE are performed by computing the estimated CSI vector as
\begin{equation}
    \hat{\mathbf{h}}=\mathbf{s}_1,
\end{equation}
since $\mathbf{s}_1$ serves as a proxy for $\mathbf{h}$.
\par
When the update gate $\mathbf{z}^{(t)}$ is fixed to zero, and all trainable parameters are set to their initial (model-based) values, the proposed PD-SBL-GRU reduces to the original PD-SBL iteration in \eqref{eq28}. This property confirms that the unfolding is faithful: learning augments the model-driven update rather than replacing it. Although alternative unfolding designs are possible, we adopt the GRU formulation, combining a probabilistic sparsity model of SBL with sequential state propagation and memory of GRU, which effectively improves the receiver performance to meet the requirements of future IoT and 6G massive communication systems.
\par
The resulting architecture integrates two complementary components: PD-SBL and GRU, which target high-accuracy recovery in massive grant-free massive access\footnote{Although Theorem~\ref{theorem1} guarantees convergence of PD-SBL, it does not directly guarantee end-to-end convergence of the learned DUN. Nevertheless, the analytical optimization trajectory implied by PD-SBL provides a structured prior and a well-behaved initialization. During backpropagation, this structure also acts as an implicit regularizer, encouraging stable training and convergence-like behavior even under complicated noise conditions.}:
\begin{itemize}
    \item \textbf{PD-SBL:} SBL provides a probabilistic framework to model user activity sparsity and to iteratively refine the estimated channel under noise.
    \item \textbf{GRU:} GRU captures dependencies across layers (iterations) via recurrent states, enabling progressive refinement by reusing information from previous layers.
    \item \textbf{PD-SBL-GRU integration:} By unfolding PD-SBL into a GRU, each recurrent cell implements a key operation of the PD-SBL update, preserving interpretability while enabling data-driven adaptation.
\end{itemize}
This combination is well-suited to grant-free massive access, where the receiver must jointly AD and CE for a large number of sporadic devices. In the next subsection, we analyze the detailed correspondence between PD-SBL and the proposed PD-SBL-GRU network.

\subsection{PD-SBL-GRU Complexity Analysis}
\begin{table*}[!t]
\centering
\caption{Computational Complexity Comparison}
\begin{tabular}{ccc}
\hline
\textbf{Algorithm/Network} & \textbf{Complexity per Iteration/Layer} & \textbf{Required Iterations/Layers} $L_{\text{req}}$ \\
\hline
Conventional SBL & $\mathcal{O}(NM^2 + M^3)$ & $\geq100$ \\
LISTA / LAMP & $\mathcal{O}(NM)$ & 15 \\
LVAMP & $\mathcal{O}(NM + M^2)$ & 15 \\
ALPGM & $\mathcal{O}(NM)$ & 16 \\
\textbf{PD-SBL (Proposed)} & $\mathcal{O}(NM^2 + M^3)$ & $\geq100$ \\
\textbf{PD-SBL-GRU (Proposed)} & $\mathcal{O}(NM^2 + M^3)$ & \textbf{12} \\
\hline
\end{tabular}
\label{tab:complexity}
\end{table*}
In this subsection, we evaluate the computational complexity of the proposed PD-SBL and PD-SBL-GRU, and compare them with conventional SBL and representative unfolded baselines, including LISTA, LAMP, LVAMP, and ALPGM. The computational complexity is dominated by the matrix operations performed in each layer/iteration. Let $L_{\text{req}}$ denote the number of iterations or layers required to achieve satisfactory convergence. For conventional SBL, computing the posterior covariance matrix and the mean involves a matrix inversion of size $M \times M$ (using the Woodbury matrix identity since typically $M < N$ in massive access) and matrix multiplications. This results in a per-iteration complexity of $\mathcal{O}(NM^2 + M^3)$. In the proposed PD-SBL-GRU network, the computations of the sub-networks $s_1^{(t)}$ and $s_2^{(t)}$ in Eq. \eqref{eqsubnetwork} also require the inversion of the $M \times M$ matrix $(\epsilon^2 \mathbf{I} + \mathbf{P} \boldsymbol{\Gamma} \mathbf{P}^\top)$, which incurs a complexity of $\mathcal{O}(M^3)$. The subsequent matrix multiplications require $\mathcal{O}(NM^2)$. The GRU gating mechanisms (reset gate, update gate, and state transitions) consist of element-wise operations with complexity $\mathcal{O}(N)$, which are negligible compared to the matrix multiplications. Therefore, the per-layer complexity of PD-SBL-GRU is bounded by $\mathcal{O}(NM^2 + M^3)$, identical to the per-iteration complexity of conventional PD-SBL and SBL. The representative benchmarks such as LISTA, LAMP, LVAMP, and ALPGM rely primarily on matrix-vector multiplications in each unfolded layer, leading to a much lower per-layer complexity of $\mathcal{O}(NM)$. A summary of the computational complexity is provided in Table \ref{tab:complexity}.
\par
While the proposed PD-SBL-GRU exhibits a higher per-layer complexity than simple DUNs (e.g., LISTA), this is an intentional structural design to preserve the Bayesian probabilistic modeling and robustness of SBL. Moreover, the total number of layers of PD-SBL-GRU is less than all current DUNs. More importantly, conventional SBL usually requires hundreds of iterations to converge due to its purely handcrafted update rules. By contrast, powered by the gated recurrent architecture and data-driven parameters, PD-SBL-GRU accurately estimates the channel within only a few layers ($L=12$ in our simulations). Therefore, the total computational cost of PD-SBL-GRU is significantly mitigated compared to conventional SBL, achieving an excellent trade-off between massive connectivity accuracy and execution latency.

\subsection{Discussion of AI-Enhanced DUNs from an Error-Source Perspective}
AI-enhanced DUNs have shown promising empirical performance on a range of signal processing and inverse problems. Nevertheless, their interpretability and theoretical guarantees are often less complete than those of classical model-based algorithms, which motivates ongoing discussion in the community. In this subsection, we provide a qualitative insight into AI-enhanced DUNs from the perspective of error sources to explain why the proposed PD-SBL-GRU theoretically exhibits superior performance. More importantly, the analysis of error sources can reveal why AI-enhanced designs are beneficial.
\par
From an error-analysis perspective, the performance gap between traditional algorithms and AI-enhanced DUNs can be discussed in terms of three representative error sources: (i) model error, (ii) structural error, and (iii) convergence and optimization error.
\begin{itemize}
    \item \textbf{Model error:} Mismatch between the assumed signal model and the true physical process (e.g., simplified channels, hardware impairments, or unmodeled interference) can lead to biased estimates. Data-driven components may partially compensate for such mismatch by learning corrections from representative training data, although their effectiveness depends on data coverage and generalization. The DUNs learn the direct mapping from input to output and have the potential to mitigate the challenges posed by model errors in complex systems, thus achieving better performance.
    \item \textbf{Structural error:} To obtain tractable updates, iterative algorithms often rely on approximations or relaxations of the original objective, such as linearizations. The solution of the approximated problem can deviate from that of the original formulation. The DUNs introduce trainable parameters and learnable nonlinearities that can reduce the impact of these approximations in a task- and data-dependent manner.
    \item \textbf{Convergence and optimization error:} Iterative methods may converge slowly, be sensitive to step-size choices, or get trapped in unfavorable stationary points for non-convex objectives, yielding suboptimal solutions under finite iterations. Furthermore, traditional algorithms typically require hundreds of iterations to obtain the final solution, making them computationally inefficient. The DUNs train iteration-dependent parameters and perform a very small number of network layers to build the network, achieving better performance while significantly reducing complexity. This demonstrates its unique advantage.
\end{itemize}
\par
In this paper, we start from the model-based PD-SBL updates and map them into a GRU-style DUN, yielding the proposed PD-SBL-GRU. From the above error-source viewpoint, PD-SBL provides a structured, sparsity-aware iterative backbone with a monotonic-decrease property under suitable step sizes (cf. Theorem~\ref{theorem1}), which helps control optimization behavior and provides a reasonable initialization for learning. As discussed in \cite{wipf2011latent}, SBL-type objectives can exhibit favorable landscape properties in certain settings, which may alleviate some optimization difficulties compared with generic non-convex formulations.
\par
Building on this backbone, the proposed PD-SBL-GRU introduces trainable parameters that can adapt the update dynamics to the data distribution and partially compensate for modeling and approximation mismatches. Therefore, PD-SBL-GRU combines the advantages of SBL and GRU, respectively, and conducts parameter training, thereby reducing the errors discussed above and achieving better performance. We emphasize that this discussion is qualitative: the learned network does not guarantee elimination of all three error sources, but it provides a practical way to balance model-based structure and data-driven flexibility. In the next section, we present numerical results to validate the effectiveness of the proposed design.

\section{Numerical Results}
In this section, we evaluate the proposed PD-SBL-GRU network for grant-free massive access in 6G massive communication. The simulation parameters are as follows unless otherwise specified: We consider $N=300$ single-antenna users uniformly distributed around a single-antenna BS. The pilot matrix $\mathbf{P}$ is generated from an i.i.d. Gaussian distribution and normalized column-wise, with pilot length $L=150$. The support of the sparse CSI vector $\mathbf{h}$ follows a Bernoulli model with activation probability $p=0.1$, and the nonzero channel coefficients are drawn from a Gaussian distribution. We adopt an OFDM uplink with carrier frequency $2$~GHz, bandwidth $B=1.4$~MHz, and $72$ subcarriers. Following the LTE resource-block definition, each RB contains $12$ subcarriers with $15$~kHz spacing over $7$ OFDM symbols per slot; the OFDM symbol duration is approximately $66.7\,\mathrm{\mu s}$, and the cyclic prefix (CP) is assumed to cover the maximum channel delay spread. The signal-to-noise ratio (SNR) is set to $20$~dB. For training, we use an online strategy with batch size $64$ and stage-wise learning-rate scheduling as in \cite{AMP_inspired}: the initial learning rate is $0.5$ and is reduced to $[0.1,0.01]$ if the loss does not decrease for $500$ iterations. 
\par
At the receiver, the BS performs AD and CE and then proceeds with data recovery using the estimated active-user set $\hat{\mathcal{K}}$ and estimated channel $\hat{\mathbf{h}}$. Since reliable data decoding depends on sufficiently accurate CE, we adopt a standard detection rule that accounts for tolerable estimation errors \cite{8961111}. Specifically, an active user $n$ is declared successfully detected if it is truly active ($a_n=1$) and its CE error is within a preset threshold $\varepsilon$:
\begin{equation}
    a_n=1\ \mathrm{and}\ |\hat{h}_n-h_n|\leq\varepsilon.
    \label{eq24}
\end{equation}
This criterion makes the AD success rate directly dependent on CE quality. In particular, a user is counted as successfully detected only when it is truly active, and its estimated channel lies within an $\varepsilon$-neighborhood of the ground truth. Therefore, the reported AD success rate is in fact a joint AD and CE metric rather than a pure support-detection metric. 

\par
For a comprehensive evaluation, we benchmark the proposed PD-SBL algorithm and PD-SBL-GRU network against several representative state-of-the-art baselines. Specifically, we consider:
\begin{itemize}
    \item \textbf{SBL} \cite{wipf2011latent}: The classical model-based sparse Bayesian inference algorithm, which serves as a traditional benchmark to demonstrate the baseline performance.
    \item \textbf{LISTA} \cite{gregor2010learning}: A pioneering deep unfolding network that maps the Iterative Shrinkage-Thresholding Algorithm (ISTA) into a learnable architecture, representing a fundamental data-driven approach for sparse recovery.
    \item \textbf{LAMP} \cite{AMP_inspired}: A LAMP network that typically offers fast convergence and efficient reconstruction in CS tasks.
    \item \textbf{LVAMP} \cite{AMP_inspired}: A learned vector AMP architecture, which extends LAMP and is known for its enhanced robustness against ill-conditioned sensing matrices.
    \item \textbf{ALPGM} \cite{10571841}: A lightweight proximal-gradient unfolding network, where each layer performs one linear gradient step followed by a proximal/shrinkage operator.
\end{itemize}
For a fair comparison, all methods are evaluated using iteration/layer settings that yield stable or converged performance under the adopted simulation setup. Specifically, for the conventional iterative methods SBL and PD-SBL, the reported iteration numbers correspond to the numbers required to satisfy a convergence tolerance of $10^{-6}$, which typically requires a few hundred iterations. For the DUN baselines LISTA, LAMP, LVAMP, ALPGM, and the proposed PD-SBL-GRU, the number of layers is 15, 15, 15, 16, and 12, respectively. 
\par
We evaluate the performance of AD and CE under these algorithms using the following two key metrics:
\begin{itemize}
    \item \textbf{AD}: We define the active user detection ratio $\mu_{\mathrm{user}}$ to measure the AD accuracy,
    \begin{equation}
        \mu_{\mathrm{user}}=\frac{\mathrm{card}(\mathcal{K}\cap\hat{\mathcal{K}})}{\mathrm{card}(\mathcal{K})}, 
    \label{eq23}
    \end{equation}
    where $\mathrm{card}(\cdot)$ denotes set cardinality, $\mathcal{K}$ is the ground-truth active-user set, and $\hat{\mathcal{K}}$ is the detected set.
    \item \textbf{CE}: We use the normalized mean square error (NMSE) to measure the CE performance,
    \begin{equation}
        \mathrm{NMSE}=10\log_{10}\frac{\|\mathbf{\hat{h}}-\mathbf{h}\|_{\mathrm{2}}^2}{\|\mathbf{h}\|_{\mathrm{2}}^2},
    \end{equation}
    where $\hat{\mathbf{h}}$ and $\mathbf{h}$ denote the estimated and true channel vectors, respectively. 
\end{itemize}
Hence, $\mu_{\mathrm{user}}$ and NMSE characterize the recovery performance from two complementary but different perspectives: NMSE reflects the average CE quality, whereas $\mu_{\mathrm{user}}$ is a stricter threshold-based metric determined by how many active users meet the success condition in \eqref{eq24}.
\par
To clearly demonstrate the role of each proposed component, we describe the numerical results from two perspectives. We first focus on the SBL family, namely SBL, PD-SBL, and PD-SBL-GRU, in order to separately illustrate the gain brought by parameter decoupling and the further gain brought by recurrent unfolding. We then compare the proposed PD-SBL-GRU with representative DUNs, including LISTA, LAMP, and LVAMP, ALPGM, to highlight its advantage over existing advanced learning-based methods.
\par
\begin{figure}[!t]
\centering
\includegraphics[width=3.45in]{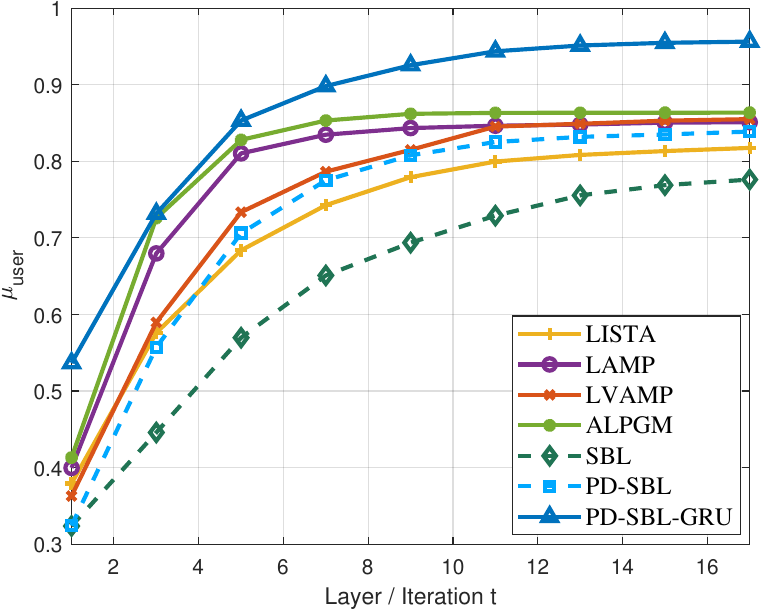}
\caption{Active user detection ratio $\mu_{user}$ versus layer/iteration $t$. $p=0.1$, $N=300$, $L=150$, $\textrm{SNR}=20 \textrm{dB}$.}
\label{p1}
\end{figure}

\begin{figure}[!t]
\centering
\includegraphics[width=3.45in]{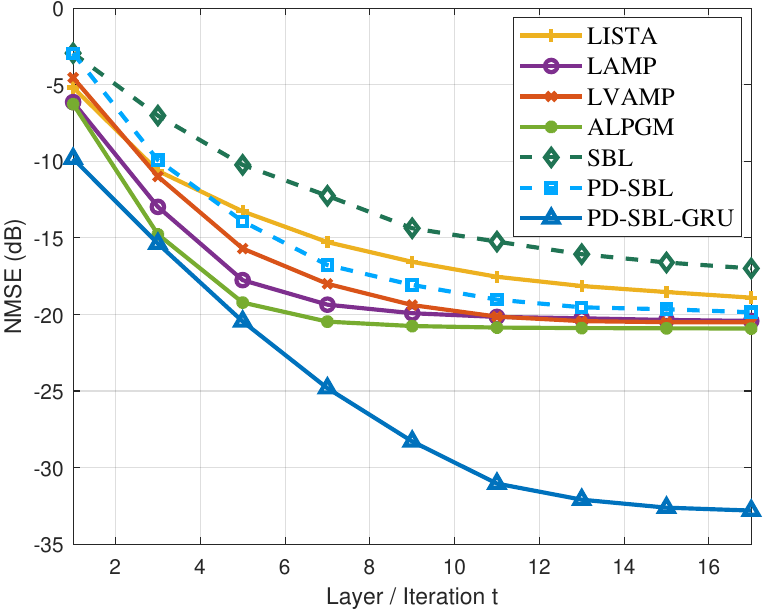}
\caption{NMSE of the estimated channel versus layer/iteration $t$. $p=0.1$, $N=300$, $L=150$, $\textrm{SNR}=20 \textrm{dB}$.}
\label{p2}
\end{figure}

\begin{figure}[!t]
\centering
\includegraphics[width=3.45in]{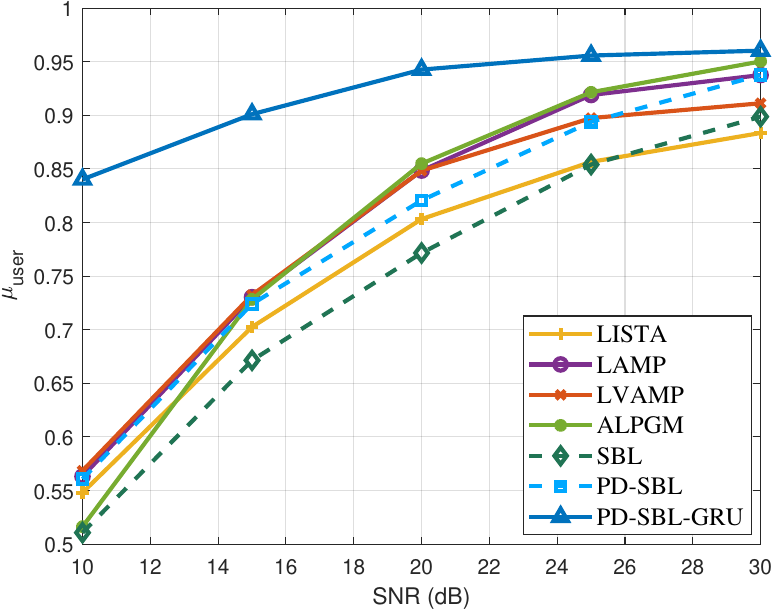}
\caption{Active user detection ratio $\mu_{user}$ versus SNR. $p=0.1$, $N=300$, $L=150$.}
\label{p3}
\end{figure}

\begin{figure}[!t]
\centering
\includegraphics[width=3.45in]{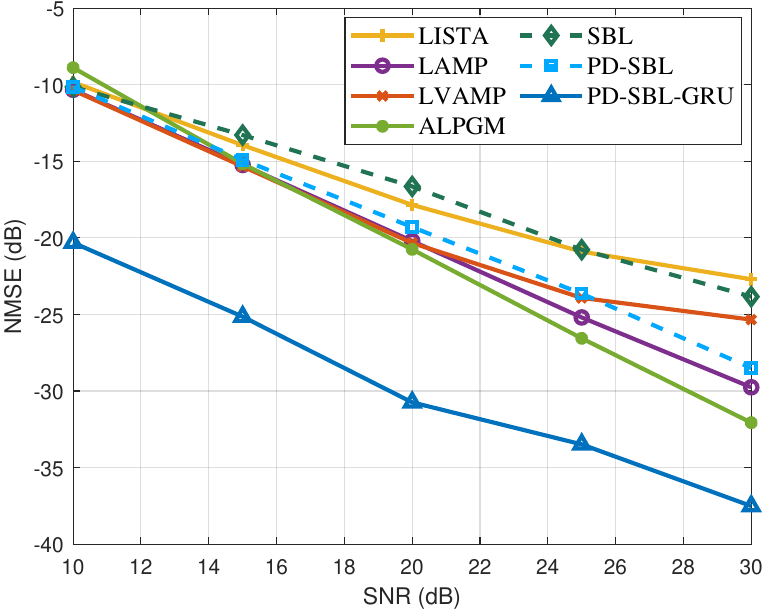}
\caption{NMSE of the estimated channel versus SNR. $p=0.1$, $N=300$, $L=150$.}
\label{p4}
\end{figure}
To study the effect of unfolding depth on AD and CE, we report $\mu_{\mathrm{user}}$ and the NMSE of the recovered sparse channel $\hat{\mathbf{h}}$ as functions of the number of iterations/layers. Since each layer of a deep unfolding network corresponds to one iteration of its underlying algorithm, the layer number provides a convenient proxy for computational budget and convergence behavior~\cite{chen2018theoretical}. From the SBL-family perspective, Fig.~\ref{p1} and Fig.~\ref{p2} show that PD-SBL consistently improves upon classical SBL. At the deepest shown layer, the $\mu_{\mathrm{user}}$ values of SBL, PD-SBL, and PD-SBL-GRU are approximately $0.78$, $0.84$, and $0.96$, respectively, while the corresponding NMSE values are about $-17.0$ dB, $-19.5$ dB, and $-32.5$ dB. This verifies that the proposed parameter decoupling is beneficial not only for unfolding, but also for sparse recovery itself. Building on PD-SBL, the proposed PD-SBL-GRU achieves a further and much more pronounced gain, indicating that the GRU-based recurrent unfolding can better exploit inter-iteration dependencies and learn data-adaptive corrections.
\par
We then compare PD-SBL-GRU with representative DUNs, including LISTA, LAMP, LVAMP, and ALPGM. As shown in Fig.~\ref{p1} and Fig.~\ref{p2}, PD-SBL-GRU reaches strong AD and CE performance with a small number of layers and outperforms the considered baselines across the tested depths. At the deepest shown layer, the best competing unfolded baseline is ALPGM, which achieves approximately $\mu_{\mathrm{user}}\approx 0.86$ and $\mathrm{NMSE}\approx -21.0$ dB, whereas PD-SBL-GRU reaches approximately $0.96$ and $-32.5$ dB. This corresponds to an absolute gain of about $0.10$ in $\mu_{\mathrm{user}}$ and roughly $11.5$ dB in NMSE, demonstrating the effectiveness of combining PD-SBL-based sparsity modeling with recurrent gated refinement.
\par
\begin{figure}[!t]
\centering
\includegraphics[width=3.45in]{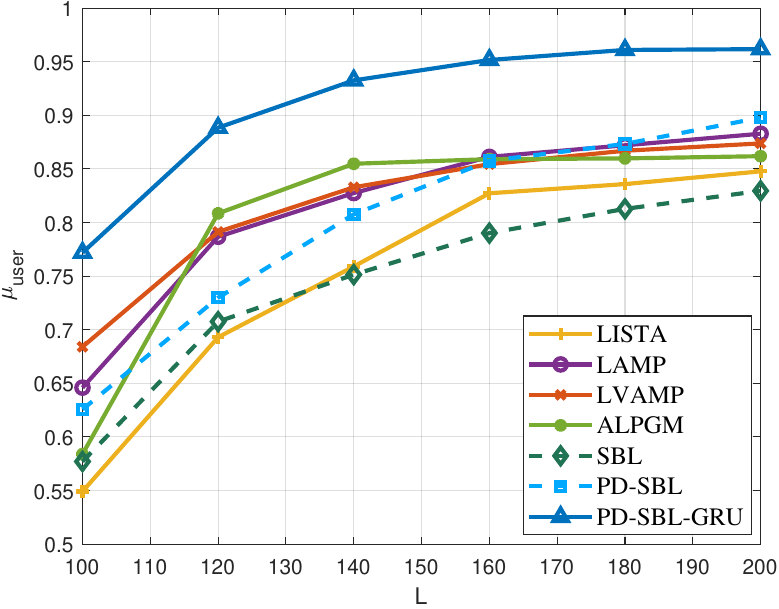}
\caption{Active user detection ratio $\mu_{user}$ versus length of pilot $L$. $p=0.1$, $N=300$, $\textrm{SNR}=20 \textrm{dB}$.}
\label{p5}
\end{figure}

\begin{figure}[!t]
\centering
\includegraphics[width=3.45in]{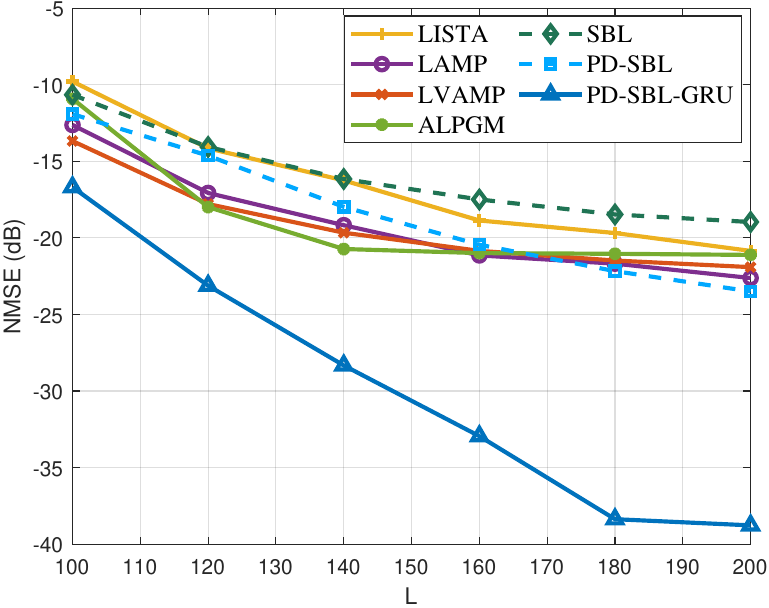}
\caption{NMSE of the estimated channel versus length of pilot $L$. $p=0.1$, $N=300$, $\textrm{SNR}=20 \textrm{dB}$.}
\label{p6}
\end{figure}
To assess robustness to noise, we evaluate PD-SBL-GRU under different SNR levels. Fig.~\ref{p3} and Fig.~\ref{p4} report the AD metric $\mu_{\mathrm{user}}$ and the CE NMSE, respectively. From the SBL-family comparison, PD-SBL remains consistently better than classical SBL across the tested SNR range, confirming that parameter decoupling improves the quality of the underlying Bayesian iterative recovery. For example, at $20$ dB, the $\mu_{\mathrm{user}}$ values of SBL, PD-SBL, and PD-SBL-GRU are approximately $0.77$, $0.82$, and $0.95$, respectively, while the corresponding NMSE values are about $-16.7$ dB, $-19.5$ dB, and $-30.5$ dB. At $30$ dB, these values become approximately $0.90$, $0.94$, and $0.96$ for $\mu_{\mathrm{user}}$, and about $-23.8$ dB, $-28.5$ dB, and $-37.5$ dB for NMSE. These results confirm that parameter decoupling improves the underlying Bayesian iterative recovery, while recurrent unfolding provides an additional and substantial gain.
\par
Compared with existing advanced DUNs, the proposed PD-SBL-GRU is competitive across the whole SNR range and achieves the best overall AD and CE performance. The gains are especially noticeable at low-to-moderate SNR. Specifically, at $10$ dB, PD-SBL-GRU achieves $\mu_{\mathrm{user}}\approx 0.84$, compared with about $0.56$ for the best competing unfolded baseline, while its NMSE is around $-20.0$ dB, nearly $9\!\sim\!10$ dB lower than the competing baselines clustered around $-10$ dB. At $20$ dB, the strongest competing baseline achieves approximately $\mu_{\mathrm{user}}\approx 0.85$ and $\mathrm{NMSE}\approx -20.5$ dB, whereas PD-SBL-GRU attains about $0.95$ and $-30.5$ dB. At high SNR, all methods approach near-perfect detection, and the performance gaps naturally narrow.
\par
We further study the impact of pilot length. As shown in Fig.~\ref{p5} and Fig.~\ref{p6}, increasing the pilot length improves all methods because more informative observations are available and the sparse recovery problem becomes less under-determined. Within the SBL family, PD-SBL consistently outperforms SBL, and PD-SBL-GRU further improves upon PD-SBL over most pilot-length settings. For example, at $L=200$, the $\mu_{\mathrm{user}}$ values of SBL, PD-SBL, and PD-SBL-GRU are approximately $0.83$, $0.90$, and $0.96$, respectively, while the corresponding NMSE values are about $-18.8$ dB, $-23.2$ dB, and $-38.5$ dB. This again confirms the two-stage benefit of the proposed design: parameter decoupling strengthens the underlying SBL backbone, and recurrent unfolding brings an additional gain.
\par
When compared with existing advanced DUNs, PD-SBL-GRU remains highly competitive and achieves significant gains in both AD and CE performance. The relative gain of PD-SBL-GRU becomes more evident as $L$ increases. The reason is that the proposed method can exploit the additional pilot information more effectively than the competing algorithms. On the one hand, the PD-SBL backbone performs coordinate-wise Bayesian reweighting and shrinkage, and its hyperparameter updates become more reliable when the pilot observations are richer and less ambiguous. On the other hand, the GRU-based unfolding can further use the improved residual information and inter-layer memory to refine the estimate across layers. By contrast, the competing baselines, including LISTA, LAMP, LVAMP, and ALPGM, although also benefiting from larger $L$, have less expressive update structures and tend to saturate earlier in the moderate-to-large pilot-length regime. Numerically, even at the shortest pilot length $L=100$, PD-SBL-GRU already achieves the best performance among all compared methods, with $\mu_{\mathrm{user}}\approx 0.77$ and $\mathrm{NMSE}\approx -16.5$ dB, compared with about $0.68$ and $-13.5$ dB for the strongest competing baseline. At $L=200$, the best competing DUNs achieves approximately $\mu_{\mathrm{user}}\approx 0.88$ and $\mathrm{NMSE}\approx -22.5$ dB, whereas PD-SBL-GRU reaches about $0.96$ and $-38.5$ dB. This corresponds to an absolute gain of about $0.08$ in $\mu_{\mathrm{user}}$ and roughly $16$ dB in NMSE. These results indicate that PD-SBL-GRU exhibits excellent performance over a wide range of pilot lengths.

\section{Conclusion}
This paper considered the uplink grant-free massive access in 6G massive communication. To improve the performance of AD and CE for massive access, we proposed the PD-SBL-GRU network, an interpretable DUN that maps the PD-SBL iterative updates into a GRU-style recurrent cell via a hybrid gating mechanism. This design combines the model-based structure of PD-SBL with the gated memory of GRU, yielding an unfolding-friendly network with clear algorithmic interpretation. Numerical results show that PD-SBL-GRU achieves competitive performance and can improve AD and CE accuracy in many tested settings, suggesting that AI-enhanced DUNs such as PD-SBL-GRU are a promising direction for future IoT and 6G massive communication.

\appendix[Proof of Theorem 1]
The proof is established upon the Majorization-Minimization (MM)\cite{7547360} and Block Successive Upper-bound Minimization (BSUM) frameworks\cite{razaviyayn2013unified}. The core principle is to construct a tractable surrogate function that majorizes the original cost function, such that minimizing the surrogate guarantees a monotonic decrease of the original objective.

The SBL cost function is given by:
\begin{equation}
    \mathcal{L}(\boldsymbol{\gamma}) = \mathbf{y}^\top (\mathbf{P}\mathbf{\Gamma} \mathbf{P}^\top + \epsilon^2 \mathbf{I})^{-1} \mathbf{y} + \log |\mathbf{P}\mathbf{\Gamma} \mathbf{P}^\top + \epsilon^2 \mathbf{I}|,
\end{equation}
where $\mathbf{\Gamma} = \text{diag}(\boldsymbol{\gamma})$. To decouple the hyperparameter vector $\boldsymbol{\gamma}$, we find upper bounds for the two terms in $\mathcal{L}(\boldsymbol{\gamma})$ respectively.

First, let $f(\boldsymbol{\gamma}) = \log |\mathbf{P}\mathbf{\Gamma} \mathbf{P}^\top + \epsilon^2 \mathbf{I}|$. Since $f(\boldsymbol{\gamma})$ is a concave function with respect to $\boldsymbol{\gamma}$, it can be globally upper-bounded by its first-order Taylor expansion at any given point $\boldsymbol{\gamma}^{(t)}$:
\begin{equation}
    f(\boldsymbol{\gamma}) \le f(\boldsymbol{\gamma}^{(t)}) + (\boldsymbol{\gamma} - \boldsymbol{\gamma}^{(t)})^\top \nabla f(\boldsymbol{\gamma}^{(t)}) \triangleq U_1(\boldsymbol{\gamma} \mid \boldsymbol{\gamma}^{(t)}).
\end{equation}

Second, for the data term $g(\boldsymbol{\gamma}) = \mathbf{y}^\top (\mathbf{P}\mathbf{\Gamma} \mathbf{P}^\top + \epsilon^2 \mathbf{I})^{-1} \mathbf{y}$, we introduce an auxiliary variable vector $\mathbf{s}_1$ and employ the variational upper bound:
\begin{equation}
    g(\boldsymbol{\gamma}) \le \epsilon^{-2} \Vert \mathbf{y} - \mathbf{P} \mathbf{s}_1 \Vert_2^2 + \mathbf{s}_1^\top \mathbf{\Gamma}^{-1} \mathbf{s}_1.
\end{equation}
Let $h(\mathbf{s}_1) = \epsilon^{-2} \Vert \mathbf{y} - \mathbf{P} \mathbf{s}_1 \Vert_2^2$. The gradient $\nabla h(\mathbf{s}_1) = -2\epsilon^{-2}\mathbf{P}^\top(\mathbf{y} - \mathbf{P}\mathbf{s}_1)$ is Lipschitz continuous with a Lipschitz constant $L = 2\epsilon^{-2} \Vert \mathbf{P}^\top \mathbf{P} \Vert_2$. According to the descent lemma, for any step size $\mu$ satisfying $\mu \le 2/L$ (which ensures $\frac{1}{\mu} \ge \frac{L}{2}$), $h(\mathbf{s}_1)$ can be bounded by a quadratic surrogate around the current estimate $\mathbf{s}_1^{(t)}$:
\begin{equation}
\begin{aligned}
    h(\mathbf{s}_1) \le & h(\mathbf{s}_1^{(t)}) + (\mathbf{s}_1 - \mathbf{s}_1^{(t)})^\top \nabla h(\mathbf{s}_1^{(t)}) \\
    & + \frac{1}{\mu} \Vert \mathbf{s}_1 - \mathbf{s}_1^{(t)} \Vert_2^2 \triangleq U_2(\mathbf{s}_1 \mid \mathbf{s}_1^{(t)}).
\end{aligned}
\end{equation}

Combining the above bounds, we construct the global surrogate function $\mathcal{U}$ at the $t$-th iteration as:
\begin{equation}
    \mathcal{U}(\boldsymbol{\gamma}, \mathbf{s}_1 \mid \boldsymbol{\gamma}^{(t)}, \mathbf{s}_1^{(t)}) = U_1(\boldsymbol{\gamma} \mid \boldsymbol{\gamma}^{(t)}) + U_2(\mathbf{s}_1 \mid \mathbf{s}_1^{(t)}) + \mathbf{s}_1^\top \mathbf{\Gamma}^{-1} \mathbf{s}_1.
\end{equation}
This surrogate function satisfies the strict majorization properties:
\begin{enumerate}
    \item \textbf{Upper Bound:} $\mathcal{L}(\boldsymbol{\gamma}) \le \mathcal{U}(\boldsymbol{\gamma}, \mathbf{s}_1 \mid \boldsymbol{\gamma}^{(t)}, \mathbf{s}_1^{(t)})$ holds for all $\boldsymbol{\gamma} \geq \mathbf{0}$ and $\mathbf{s}_1$.
    \item \textbf{Tightness:} The equality $\mathcal{L}(\boldsymbol{\gamma}^{(t)}) = \mathcal{U}(\boldsymbol{\gamma}^{(t)}, \mathbf{s}_1^{(t)} \mid \boldsymbol{\gamma}^{(t)}, \mathbf{s}_1^{(t)})$ holds if and only if $\mathbf{s}_1$ achieves its optimal value $\mathbf{s}_1^{(t)} = \mathbf{\Gamma}^{(t)} \mathbf{P}^\top (\mathbf{P} \mathbf{\Gamma}^{(t)} \mathbf{P}^\top + \epsilon^2 \mathbf{I})^{-1} \mathbf{y}$.
\end{enumerate}

According to the Block Successive Upper-bound Minimization (BSUM) framework, the coordinate-wise updating rules of the PD-SBL algorithm are equivalent to minimizing this surrogate function in an alternating fashion:
\begin{equation}
    \gamma^{(t+1)} = \arg \min_{\gamma \ge 0} \mathcal{U}(\gamma, s_{1}^{(t)} | \gamma^{(t)}, s_{1}^{(t)})
\end{equation}
\begin{equation}
    s_{1}^{(t+1)} = \arg \min_{s_{1}} \mathcal{U}(\gamma^{(t+1)}, s_{1} | \gamma^{(t)}, s_{1}^{(t)})
\end{equation}
Consequently, we obtain the following rigorous monotonic inequality chain:
\begin{equation}
\begin{aligned}
    \mathcal{L}(\boldsymbol{\gamma}^{(t+1)}) 
    &\le \mathcal{U}(\boldsymbol{\gamma}^{(t+1)}, \mathbf{s}_1^{(t+1)} \mid \boldsymbol{\gamma}^{(t)}, \mathbf{s}_1^{(t)}) \\
    &\le \mathcal{U}(\boldsymbol{\gamma}^{(t+1)}, \mathbf{s}_1^{(t)} \mid \boldsymbol{\gamma}^{(t)}, \mathbf{s}_1^{(t)}) \\
    &\le \mathcal{U}(\boldsymbol{\gamma}^{(t)}, \mathbf{s}_1^{(t)} \mid \boldsymbol{\gamma}^{(t)}, \mathbf{s}_1^{(t)}) \\
    &= \mathcal{L}(\boldsymbol{\gamma}^{(t)}).
\end{aligned}
\end{equation}
This ensures that the cost function $\mathcal{L}(\boldsymbol{\gamma})$ is monotonically non-increasing over iterations. Since the covariance matrix $(\mathbf{P}\mathbf{\Gamma} \mathbf{P}^\top + \epsilon^2 \mathbf{I})$ is strictly positive definite for $\epsilon^2 > 0$ and $\boldsymbol{\gamma} \succeq \mathbf{0}$, $\mathcal{L}(\boldsymbol{\gamma})$ is bounded from below. A monotonically decreasing sequence bounded from below is guaranteed to converge. Furthermore, based on the BSUM framework, the gradient matching property at the expansion points ensures that the sequence converges to a stationary point of $\mathcal{L}(\boldsymbol{\gamma})$. Now the proof is completed.
\bibliographystyle{IEEEtran}  
\bibliography{reference.bib}

@article{wipf2004sparse,
  title={Sparse Bayesian learning for basis selection},
  author={Wipf, David P and Rao, Bhaskar D},
  journal={IEEE Trans. Signal Process.},
  volume={52},
  number={8},
  pages={2153--2164},
  month={Jul.},
  year={2004},
  publisher={IEEE}
}

@ARTICLE{AMP_inspired,
  author={Borgerding, Mark and Schniter, Philip and Rangan, Sundeep},
  journal={IEEE Trans. Signal Process.}, 
  title={AMP-inspired Deep Networks for Sparse Linear Inverse Problems}, 
  month={Aug.},
  year={2017},
  volume={65},
  number={16},
  pages={4293-4308}
}

@article{chen2018theoretical,
  title={Theoretical linear convergence of unfolded {ISTA} and its practical weights and thresholds},
  author={Chen, Xiaohan and Liu, Jialin and Wang, Zhangyang and Yin, Wotao},
  journal={Adv. neural inf. proces. syst.},
  pages={9061-9071},
  month={Dec.},
  year={2018}
}

@article{gao2023compressive,
  title={Compressive-sensing-based grant-free massive access for {6G} massive communication},
  author={Gao, Zhen and Ke, Malong and Mei, Yikun and Qiao, Li and Chen, Sheng and Ng, Derrick Wing Kwan and Poor, H Vincent},
  journal={IEEE Internet Things J.},
  volume={11},
  number={5},
  pages={7411--7435},
  month={Mar.},
  year={2024},
  publisher={IEEE}
}

@article{chen2024signal,
  title={Signal processing and learning for next generation multiple access in {6G}},
  author={Chen, Wei and Liu, Yuanwei and Jafarkhani, Hamid and Eldar, Yonina C and Zhu, Peiying and Letaief, Khaled B},
  journal={IEEE J. Sel. Top. Signal Process.},
  volume={18},
  number={7},
  pages={1146-1177},
  month={Oct.},
  year={2024},
  publisher={IEEE}
}

@article{choi2021grant,
  title={Grant-free random access in machine-type communication: Approaches and challenges},
  author={Choi, Jinho and Ding, Jie and Le, Ngoc-Phuc and Ding, Zhiguo},
  journal={IEEE Wireless Commun.},
  volume={29},
  number={1},
  pages={151--158},
  month={Feb.},
  year={2022},
  publisher={IEEE}
}

@article{bai2022data,
  title={Data-driven compressed sensing for massive wireless access},
  author={Bai, Yanna and Chen, Wei and Sun, Feifei and Ai, Bo and Popovski, Petar},
  journal={IEEE Commun. Mag.},
  volume={60},
  number={11},
  pages={28--34},
  month={Nov.},
  year={2022},
  publisher={IEEE}
}

@inproceedings{liang2023cluster,
  title={Cluster-Specific Dictionary Learning Based Active User Detection for {mMTC} With Massive {MIMO}},
  author={Liang, Shiyu and Chen, Wei and Wang, Ning and Ai, Bo},
  booktitle={Proc. - IEEE Glob. Commun. Conf., GLOBECOM},
  pages={5823--5828},
  month={Dec.},
  year={2023},
}

@article{donoho2009message,
  title={Message-passing algorithms for compressed sensing},
  author={Donoho, David L and Maleki, Arian and Montanari, Andrea},
  journal={Proc. Natl. Acad. Sci. U.S.A.},
  volume={106},
  number={45},
  pages={18914--18919},
  month={Nov.},
  year={2009},
  publisher={National Academy of Sciences}
}

@article{chen2018sparse,
  title={Sparse activity detection for massive connectivity},
  author={Chen, Zhilin and Sohrabi, Foad and Yu, Wei},
  journal={IEEE Trans. Signal Process.},
  volume={66},
  number={7},
  pages={1890--1904},
  month={Apr.},
  year={2018},
  publisher={IEEE}
}

@article{chen2021joint,
  title={Joint activity detection and channel estimation in massive {MIMO} systems with angular domain enhancement},
  author={Chen, Wei and Xiao, Han and Sun, Lei and Ai, Bo},
  journal={IEEE Trans. Wireless Commun.},
  volume={21},
  number={5},
  pages={2999--3011},
  month={May},
  year={2022},
  publisher={IEEE}
}

@inproceedings{gregor2010learning,
  title={Learning fast approximations of sparse coding},
  author={Gregor, Karol and LeCun, Yann},
  booktitle={ICML - Proc., Int. Conf. Mach. Learn.},
  pages={399--406},
  month={Jun.},
  year={2010}
}

@inproceedings{bai2022dictionary,
  title={Dictionary learning based channel estimation and activity detection for {mMTC} with massive MIMO},
  author={Bai, Yuan and Chen, Wei and Bai, Yanna and Ai, Bo},
  booktitle={IEEE Int Conf Commun.},
  pages={2272--2277},
  month={May},
  year={2022}
}

@INPROCEEDINGS{10615768,
  author={Li, Tao and Jiang, Yanxiang and Huang, Yige and Zhu, Pengcheng and Zheng, Fu-Chun and Wang, Dongming},
  booktitle={IEEE Int. Conf. Commun. Workshops, ICC Workshops}, 
  title={Model-Based Deep Learning for Massive Access in mmWave Cell-Free Massive {MIMO} System}, 
  month={Jun.},
  year={2024},
  volume={},
  number={},
  pages={828-833}
}

@ARTICLE{5419071,
  author={Wipf, David and Nagarajan, Srikantan},
  journal={IEEE J. Sel. Top. Signal Process.}, 
  title={Iterative Reweighted  $\ell_1$ and  $\ell_2$ Methods for Finding Sparse Solutions}, 
  month={Apr.},
  year={2010},
  volume={4},
  number={2},
  pages={317-329},
  doi={10.1109/JSTSP.2010.2042413}
}

@inproceedings{he2017bayesian,
 author = {He, Hao and Xin, Bo and Ikehata, Satoshi and Wipf, David},
 booktitle = {Adv. neural inf. proces. syst.},
 title = {From {Bayesian} Sparsity to Gated Recurrent Nets},
 volume = {30},
 month = {Dec.},
 year = {2017}
}

@book{boyd2004convex,
  title={Convex optimization},
  author={Boyd, Stephen P and Vandenberghe, Lieven},
  year={2004},
  publisher={Cambridge university press}
}

@article{wipf2011latent,
  title={Latent variable {Bayesian} models for promoting sparsity},
  author={Wipf, David P and Rao, Bhaskar D and Nagarajan, Srikantan},
  journal={IEEE Trans. Inf. Theory},
  volume={57},
  number={9},
  pages={6236--6255},
  month={Sep.},
  year={2011},
  publisher={IEEE}
}

@ARTICLE{chen2024asynchronous,
  author={Chen, Ao and Chen, Wei and Ai, Bo and Popovski, Petar},
  journal={IEEE Trans. Wireless Commun.}, 
  title={Asynchronous Random Access in Massive MIMO Systems Facilitated by the Delay-Angle Domain}, 
  year={2026},
  volume={25},
  number={},
  page={1515-1528},
  doi={10.1109/TWC.2025.3591204}
}

@ARTICLE{9903376,
  author={Bai, Yanna and Chen, Wei and Sun, Feifei and Ai, Bo and Popovski, Petar},
  journal={IEEE Commun. Mag.}, 
  title={Data-Driven Compressed Sensing for Massive Wireless Access}, 
  month={Nov.},
  year={2022},
  volume={60},
  number={11},
  pages={28-34},
  doi={10.1109/MCOM.004.2200164}
}

@ARTICLE{9605579,
  author={Bai, Yanna and Chen, Wei and Ai, Bo and Zhong, Zhangdui and Wassell, Ian J.},
  journal={IEEE J. Sel. Areas Commun.}, 
  title={Prior Information Aided Deep Learning Method for Grant-Free {NOMA} in {mMTC}}, 
  month={Jan.},
  year={2022},
  volume={40},
  number={1},
  pages={112-126},
  doi={10.1109/JSAC.2021.3126071}
}

@ARTICLE{10304065,
  author={Bai, Yanna and Chen, Wei and Ai, Bo and Popovski, Petar},
  journal={IEEE Trans. Wireless Commun.}, 
  title={Deep Learning for Asynchronous Massive Access With Data Frame Length Diversity},
  month={Jun.},
  year={2024},
  volume={23},
  number={6},
  pages={5529-5540},
  doi={10.1109/TWC.2023.3326952}
}

@ARTICLE{9390399,
  author={Zhu, Weifeng and Tao, Meixia and Yuan, Xiaojun and Guan, Yunfeng},
  journal={IEEE Trans. Wireless Commun.}, 
  title={Deep-Learned Approximate Message Passing for Asynchronous Massive Connectivity}, 
  month={Aug.},
  year={2021},
  volume={20},
  number={8},
  pages={5434-5448},
  doi={10.1109/TWC.2021.3067903}}

@ARTICLE{10571841,
  author={Zou, Yinan and Zhou, Yong and Chen, Xu and Eldar, Yonina C.},
  journal={IEEE Trans. Wireless Commun.}, 
  title={Proximal Gradient-Based Unfolding for Massive Random Access in {IoT} Networks}, 
  month={Oct.},
  year={2024},
  volume={23},
  number={10},
  pages={14530-14545},
  doi={10.1109/TWC.2024.3416375}}

@ARTICLE{8000687,
  author={Sun, Yin and Uysal-Biyikoglu, Elif and Yates, Roy D. and Koksal, C. Emre and Shroff, Ness B.},
  journal={IEEE Trans. Inf. Theory}, 
  title={Update or Wait: How to Keep Your Data Fresh}, 
  month={Nov.},
  year={2017},
  volume={63},
  number={11},
  pages={7492-7508},
  doi={10.1109/TIT.2017.2735804}}

@ARTICLE{10192549,
  author={Ma, Zhe and Wu, Wen and Gao, Feifei and Shen, Xuemin},
  journal={IEEE Trans. Wireless Commun.}, 
  title={Model-Driven Deep Learning for Non-Coherent Massive Machine-Type Communications}, 
  month={Mar.},
  year={2024},
  volume={23},
  number={3},
  pages={2197-2211},
  doi={10.1109/TWC.2023.3296218}}

@ARTICLE{8961111,
  author={Ke, Malong and Gao, Zhen and Wu, Yongpeng and Gao, Xiqi and Schober, Robert},
  journal={IEEE Trans. Signal Process.}, 
  title={Compressive Sensing-Based Adaptive Active User Detection and Channel Estimation: Massive Access Meets Massive MIMO}, 
  month={Jan.},
  year={2020},
  volume={68},
  number={},
  pages={764-779},
  doi={10.1109/TSP.2020.2967175}}

@ARTICLE{10908985,
  author={Yang, Boran and Zhang, Xiaoxu and Hao, Li and Karagiannidis, George K.},
  journal={IEEE Trans. Wireless Commun.}, 
  title={Joint Activity Detection and Channel Estimation in {MIMO} Grant-Free Random Access Networks}, 
  month={Jun.},
  year={2025},
  volume={24},
  number={6},
  pages={4793-4808},
  doi={10.1109/TWC.2025.3544231}}

@ARTICLE{10980184,
  author={Marinello Filho, José Carlos and Abrão, Taufik and Hossain, Ekram and Mezghani, Amine},
  journal={IEEE Trans. Wireless Commun.}, 
  title={Grant-Free Random Access for {RIS}-Aided Machine-Type Communication}, 
  month={Sep.},
  year={2025},
  volume={24},
  number={9},
  pages={7794-7808},
  doi={10.1109/TWC.2025.3562959}}

@ARTICLE{11202965,
  author={De Crescenzo, Dania and Testi, Enrico and Paolini, Enrico},
  journal={IEEE Wireless Commun. Lett.}, 
  title={Deep Learning for Replica Detection and Combining in Asynchronous Grant-Free {mMTC}}, 
  month={Oct.},
  year={2025},
  volume={15},
  number={},
  pages={225-229},
  doi={10.1109/LWC.2025.3621311}}

@ARTICLE{11025816,
  author={Zhang, Luyuan and Liu, An and Xu, Xiaoxia and Mu, Xidong and Liu, Yuanwei},
  journal={IEEE Trans. Commun.}, 
  title={Two-Stage Reinforcement Learning for {MIMO-NOMA} With Hard-Latency Constraints}, 
  month={Jun.},
  year={2025},
  volume={73},
  number={11},
  pages={11138-11153},
  doi={10.1109/TCOMM.2025.3576919}}

@ARTICLE{11180822,
  author={Lin, Yushen and Wang, Kaidi and Huang, Wenqi and Ding, Zhiguo},
  journal={IEEE Trans. Wireless Commun.}, 
  title={Federated Learning Over Wireless Networks: {Optimizing} Performance with {NOMA} and Power Allocation}, 
  month={Sep.},
  year={2025},
  volume={},
  number={},
  note={{Early} Access},
  doi={10.1109/TWC.2025.3611589}}

@ARTICLE{7547360,
  author={Sun, Ying and Babu, Prabhu and Palomar, Daniel P.},
  journal={IEEE Trans. Signal Process.}, 
  title={Majorization-Minimization Algorithms in Signal Processing, Communications, and Machine Learning}, 
  month={Feb.},
  year={2017},
  volume={65},
  number={3},
  pages={794-816},
  doi={10.1109/TSP.2016.2601299}}

@article{razaviyayn2013unified,
  title={A unified convergence analysis of block successive minimization methods for nonsmooth optimization},
  author={Razaviyayn, Meisam and Hong, Mingyi and Luo, Zhi-Quan},
  journal={SIAM J. Optim.},
  volume={23},
  number={2},
  pages={1126--1153},
  month={Jan.},
  year={2013},
  publisher={SIAM}
}

@article{you2025next,
  title={Next generation advanced transceiver technologies for {6G} and beyond},
  author={You, Changsheng and Cai, Yunlong and Liu, Yuanwei and Di Renzo, Marco and Duman, Tolga M and Yener, Aylin and Swindlehurst, A Lee},
  journal={IEEE J. Sel. Areas Commun.},
  volume={43},
  number={3},
  pages={582--627},
  year={2025},
  month={Mar.},
  publisher={IEEE}
}

@article{wang2023road,
  title={On the road to {6G}: Visions, requirements, key technologies, and testbeds},
  author={Wang, Cheng-Xiang and You, Xiaohu and Gao, Xiqi and Zhu, Xiuming and Li, Zixin and Zhang, Chuan and Wang, Haiming and Huang, Yongming and Chen, Yunfei and Haas, Harald and others},
  journal={IEEE Commun. Surveys Tut.},
  volume={25},
  number={2},
  pages={905--974},
  year={2023},
  month={2nd Quart.},
  publisher={IEEE}
}

@article{beck2009fast,
  title={A fast iterative shrinkage-thresholding algorithm for linear inverse problems},
  author={Beck, Amir and Teboulle, Marc},
  journal={SIAM J. on Imaging Sciences},
  volume={2},
  number={1},
  pages={183--202},
  year={2009},
  publisher={SIAM}
}

\vspace{12pt}

\end{document}